\documentclass[letterpaper,journal]{IEEEtran}
\usepackage{amsmath,amsfonts}
\usepackage{amssymb}
\usepackage{array}
\usepackage{textcomp}
\usepackage{stfloats}
\usepackage{hyperref}
\usepackage{xfrac}
\usepackage{url}
\usepackage{cite}
\usepackage{mathrsfs}
\usepackage{verbatim}
\usepackage{booktabs}
\usepackage{adjustbox}
\usepackage{graphicx}
\usepackage{color}
\usepackage{xcolor,soul,framed} 
\colorlet{shadecolor}{yellow}
\usepackage{multirow}

\def\BibTeX{{\rm B\kern-.05em{\sc i\kern-.025em b}\kern-.08em
    T\kern-.1667em\lower.7ex\hbox{E}\kern-.125emX}}
\usepackage{balance}

\usepackage{lipsum}
\newlength{\Lnote}

\usepackage{amsmath,amssymb}
\usepackage{booktabs}
\usepackage{array}
\usepackage{tikz}
\usetikzlibrary{arrows.meta,positioning,fit,backgrounds,calc}
\usepackage{algorithm}
\usepackage{algpseudocode}
\usepackage{hyperref}
\usepackage{subcaption}
\usepackage{multirow, tabularx}
\usepackage{graphicx}
\usepackage{epstopdf}

\usetikzlibrary{arrows.meta,positioning,fit,backgrounds,shadows.blur,calc}

\definecolor{envFill}{HTML}{EAF2FB}
\definecolor{envEdge}{HTML}{3B7DD8}
\definecolor{envText}{HTML}{1C4E80}

\definecolor{agentFill}{HTML}{FFF1E6}
\definecolor{agentEdge}{HTML}{E8821E}
\definecolor{agentText}{HTML}{9E5410}

\definecolor{simFill}{HTML}{E8F6EC}
\definecolor{simEdge}{HTML}{2EA84F}
\definecolor{simText}{HTML}{1C6E33}

\definecolor{rewFill}{HTML}{FDEAEA}
\definecolor{rewEdge}{HTML}{D9534F}
\definecolor{rewText}{HTML}{8E2B28}

\definecolor{trainFill}{HTML}{EEEEF2}
\definecolor{trainEdge}{HTML}{7A7A8C}

\definecolor{inkFlow}{HTML}{2B2B33}
\definecolor{ghostFlow}{HTML}{9A9AA6}

\begin{document}
\title{Liquid Reinforcement Learning-Based Beamtracking in RIS-empowered Wireless Networks}

\author{Vasileios Kouvakis,~\IEEEmembership{Student Member,~IEEE}, Stylianos E. Trevlakis,~\IEEEmembership{Member,~IEEE}, Athanasios Chrysologou~\IEEEmembership{Senior Member, ~IEEE},   Theodoros A. Tsiftsis,~\IEEEmembership{Senior Member, ~IEEE}, \and and Alexandros-Apostolos A. Boulogeorgos,~\IEEEmembership{Senior Member,~IEEE}
\thanks{V. Kouvakis is with the Department of Electrical and Computer Engineering, University of Western Macedonia, 50100, Kozani, Greece, and with the Department of Research and Development, InnoCube P.C., 55534 Thessaloniki, Greece.}
\thanks{S. E. Trevlakis is with the Department of Research and Development, InnoCube P.C., 55534 Thessaloniki, Greece.}
\thanks{T. A. Tsiftsis is with the Department of Informatics and Telecommunications, University of Thessaly, Ampliani Campus, 35100, Lamia, Greece.}
\thanks{A. Chrysologou and A. -A. A. Boulogeorgos are with the Department of Electrical and Computer Engineering, Democritus University of Thrace, 69100, Xánthi, Greece.}
\thanks{This work was funded by the European Union's HORIZON-JU-SNS-2025 Research and Innovation Programme under Grant $101291589$.}}

\markboth{Journal of \LaTeX\ Class Files,~Vol.~18, No.~9, September~2020}%
{Liquid Reinforcement Learning Based Beamtracking in RIS-empowered Wireless Networks}

\maketitle

\begin{abstract}
The temporal, non-stationary nature of mobile wireless channels, constrained by energy and latency requirements RIS controllers, constitute a paradigm shift from conventional artificial neural networks towards brain-inspired models that natively process time-varying signals. In this paper, we leverage liquid neural networks (LNNs) and spiking neural networks (SNNs) to establish a reinforcement learning (RL) framework that performs   predictive beam tracking of reconfigurable intelligent surfaces (RISs) in dynamic wireless environments. The proposed framework formulates RIS phase adaptation as one-step-ahead predictive control, in which the actor observes only the recent trajectory of a mobile user and is scored at the position the user reaches next. A systematic and fair evaluation methodology is established based on ray-tracing end-to-end simulation of a dynamic urban   environment. The comparative analysis isolates the impact of LNN, SNN and conventional artificial neural network (ANN) actors under identical environments, critics, and training algorithms. The results reveal that the discrete spiking behavior of SNNs and the feed-forward ANN baseline fall short of the continuous-time dynamics of LNNs, which consistently achieve higher coverage robustness in combination with higher data rate compared to their SNN and ANN counterparts.      
\end{abstract}

\begin{IEEEkeywords}
Beam tracking, liquid neural networks (LNNs), reconfigurable intelligent surfaces (RISs), reinforecement learning (RL), spiking neural networks (SNNs), wireless networks.  

\end{IEEEkeywords}

\IEEEpeerreviewmaketitle

\section{Introduction}
To deal with the spectrum scarcity, while enabling massive and high-data rate connectivity, wireless systems operate both in the sub-6~GHz band and in higher-frequency bands, such as millimeter wave and terahertz (THz)~\cite{8387218}. Across these bands, beamforming is a key enabler for enhancing the received signal strength and coverage, while in the higher-frequency bands, counterbalancing the inherent channel attenuation and penetration losses requires the establishment and maintenance of directional line-of-sight (LoS) links~\cite{9583918}. 

To achieve this, the base station (BS) needs to acquire knowledge concerning the user equipment (UE) current direction and estimate or predict UE's future direction. This realization has become the starting point for several beam tracking related published contributions. For example, in~\cite{8624505}, after recognizing the highly nonlinear nature of mmWave channels in mobile scenarios, the authors articulated two particle filtering-based beam tracking approaches, However, such particle filtering-based approaches rely on explicitly defined state-transition and observation models and require a large number of particles to capture the channel's nonlinear dynamics, resulting in high computational complexity. In~\cite{8025577}, an extended Kalman filter was used to track the mmWave mobile channel changes and adapt the transmission beamforming weights. The authors of~\cite{10185655} presented an event-based beam tracking and dynamic beam adaptation approach as a solution of a multi-objective optimization problem that aims to maximize the pilot transmission periodicity, as well as the data rate, while minimizing the outage probability in THz wireless systems. As a response to the nonlinear nature of mmWave channels, the authors of~\cite{9492142}, presented three deep learning assisted beam tracking schemes. The first scheme adopted a convolution neural network to predict the UE direction based on the instantaneous received signal strength. The second scheme adopted a long-short term memory network for tracking the movement of users and calibrating the beam direction based on the received signals of prior beam training. The third scheme used an adaptive beam training strategy in order to select partial wide beams to be trained based on the prior received signals. However,~\cite{10185655} relies on model-based optimization that must be re-solved at every triggered event, while~\cite{9492142} requires large labelled datasets and still depends on codebook-based beam training. Moreover, neither addresses RIS-assisted systems, where many reflecting elements must be configured jointly.

In~\cite{9400879}, the authors introduced a beam tracking scheme that is built upon the delay-phase precoding structure of THz massive multiple-input multiple-output systems. A unified three dimensional beam tracking for quadruple-uniform planar array was articulated in~\cite{9547829}. Recognizing the complexity of beam tracking in mmWave vehicular communication, the authors of~\cite{8734054} treated beam tracking as  a multi-class classification problem and presented a situational-aware machine learning (ML)-based~solution.  The authors of~\cite{11412368} introduced a green learning-based prediction model for fifth generation new radio beam management and tracking in wireless networks. Finally, a review of the ML-based beam tracking approaches in directional wireless networks was reported in~\cite{11130575}. 

Although the aforementioned beam tracking approaches minimize the outage probability of directional communication systems, they are not able to counterbalance the impact of blockage. In this direction, reconfigurable intelligent surfaces (RISs) have been widely recognized as a key element that, by creating alternative paths, can maintain the LoS nature of the links~\cite{9095301,9320587,9669002,Boulogeorgos2025Holographic}. However, even small RIS reconfiguration errors can result in high misalignment errors and, in turn, lead to important reliability degradations~\cite{9593236}. In other words, beam-tracking is the cornerstone for mobility management in  RIS-empowered wireless systems. Moreover, notice that due to the existence of cascaded channels, in RIS-empowered wireless systems, it is very difficult or even impossible for conventional approaches to estimate the current or predict the future mobile UE direction or position.     

Motivated by this, the authors of~\cite{10758383} introduced a deep learning framework that employs a recurrent neural network to automatically summarize the time-varying channel state information obtained from the periodically received pilots into state vectors and a graph neural network that translates the state vectors to RIS reflection coefficients. Similarly, in~\cite{10552229}, the authors presented a feedback deep neural network for providing high-accurate channel estimations and determining the optimal RIS configurations. An  intelligent angle map-based beam tracking scheme for RIS-empowered mmWave systems was presented in~\cite{11347574}. 

The above ML-based beam tracking approaches require large datasets for training and validation and also their training latency is high. As a result, their applicability in realistic scenarios is questionable. Additionally, an important limitation arises from the temporal dynamics of RIS control rather than from the amount of available data.  Many learning-based RIS control approaches rely either on a static user position or on previous positions to predict future directions. Such approaches may overlook richer directional information, such as the direction vectors associated with each observed position, which can provide a more informative representation of the user's movement and help anticipate future channel conditions.

Recognizing the need for data efficient ML approaches for beam tracking in RIS-empowered wireless systems that require small training datasets; motivates the present work. Accordingly, we formulate RIS control for a mobile user as a predictive tracking problem and compare three ML models within an otherwise identical framework. Specifically, we treat {the recent trajectory of the UE,} as a time series and investigate novel ML approaches, including spiking and liquid neural networks \cite{zhu2024robust, zhu2025liquid}, that can recognize and exploit temporal dependencies{, and compare them with a conventional feed-forward ANN}. The technical contributions of this work are as follows:

\begin{itemize}
    \item We formulate RIS beam tracking as one-step-ahead predictive control and build an environment that enforces it via an Reinforcement Learning (RL) framework. The receiver is driven along a street network by a mobility model rather than being placed at random positions at each step; the agent observes a window of $K$ past positions and never the future one; and the phase profile it emits is scored by the data rate it delivers at the position the receiver reaches one control step later. The scoring position is withheld from the observation by construction, so the task cannot be solved by lookup.
    \item We introduce an RL framework that uses either an LNN, SNN or ANN actor with identical observation, action parameterization, exploration width, critic, reward and route distribution. Thus, any measured difference is attributable to the neuron model of the actor. Moreover, we provide a complexity analysis of the three actors and of the training procedure, which shows that the SNN and LNN actors share the same asymptotic order, $\mathcal{O}(KD^2)$.
    \item Finally, we simulate a realistic environment using ray-tracing-based approaches and assess the performance of the presented frameworks in terms of {achievable data rate, fraction of the optimal data rate, rate coverage and step-by-step tracking behaviour}.
\end{itemize}

The rest of this paper is organized as follows: Section~\ref{S:System_model} describes the system and signal models. The RL-based beamtracking approaches accompanied by the complexity analysis are articulated in Section~\ref{S:BeamTracking}. The definitions of the performance metrics that are used to assess the efficiency of the presented framework are reported in Section~\ref{S:Performance_metrics}. Numerical results accompanied by engineering insights are provided in Section~\ref{S:Results}. Finally, Section~\ref{S:Conclusions} concludes the paper and summarizes its key findings.  

\textit{Notation:} Scalars, vectors and matrices are denoted by   italic, bold lowercase and bold uppercase letters, respectively.   $(\cdot)^T$, $(\cdot)^{\mathsf{H}}$ and $(\cdot)^*$ denote the transpose,   Hermitian transpose and complex conjugate, respectively. $|\cdot|$   and $\|\cdot\|$ denote the absolute value and the Euclidean norm,   $\odot$ denotes the Hadamard (element-wise) product, while   $\mathrm{diag}(\cdot)$ denotes a diagonal matrix with the given   entries on its main diagonal and $\mathbf{I}_M$ is the $M\times M$   identity matrix. $\mathbb{C}^{P\times Q}$ and $\mathbb{R}^{Q}$   denote the spaces of $P\times Q$ complex matrices and   $Q$-dimensional real vectors, respectively. $\mathbb{E}[\cdot]$   denotes the expectation operator, and $\mathcal{N}(\mu,\sigma^2)$   and $\mathcal{CN}(\mu,\sigma^2)$ denote the real and circularly   symmetric complex Gaussian distributions with mean $\mu$ and   variance $\sigma^2$, respectively. Finally, $[k]$ indexes the   $k$-th subcarrier and $(t)$ the $t$-th control instant.

\section{System Model} \label{S:System_model}
\begin{figure}
    \centering
    \includegraphics[width=\linewidth]{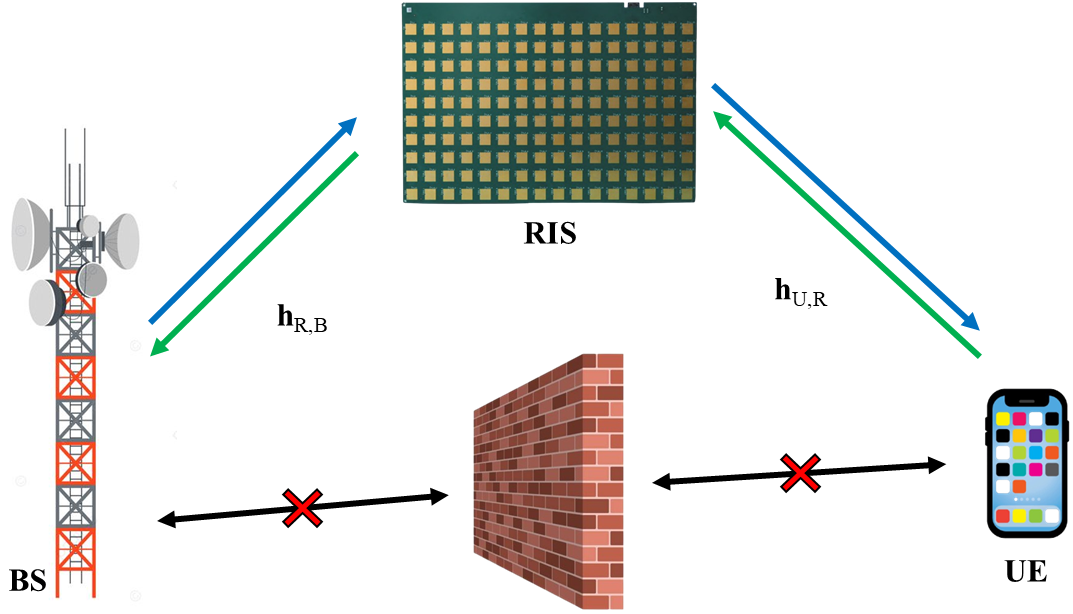}
    \caption{RIS-assisted wireless communication system.}
    \label{fig:system_model}
\end{figure}
Consider the time-division duplexing (TDD) multi-carrier communication system, which is depicted in~Fig.~\ref{fig:system_model} and comprises a multi-antenna BS that is equipped with $M$ antennas, a RIS that consists of $N$ passive reflecting elements and a UE. We assume a scenario where the direct LoS link between the BS and the UE is completely obstructed; thus, communication is strictly facilitated via the RIS-assisted cascaded channel~\cite{11206384}. The phase of each unit cell can be adaptively modified by a control mechanism which links the BS to the unit cells of the RIS. A processor can optimize the phases of the unit cells using RL and manage the transition between channel estimation mode and signal reflection mode. The total available bandwidth is divided into $K_c$ orthogonal subcarriers leveraging orthogonal frequency-division multiplexing (OFDM). To support high spectral efficiency, the system utilizes a finite-alphabet 16-ary quadrature amplitude modulation (16-QAM) scheme.

Since the UE is mobile, the geometry is not fixed and every quantity that depends on it is indexed by the control instant. Let $t\in\{0,1,2,\dots\}$ index control instants spaced by $T_s$, let $\mathbf{p}(t)\in\mathbb{R}^3$ be the UE position at instant $t$, and let $\boldsymbol{\Phi}(t)$ be the reflection matrix configured at instant $t$. Channel responses inherit the index: $\mathbf{G}[k]$ remains fixed because the BS and the RIS do not move, whereas $\mathbf{h}_r^{\mathsf{H}}[k,t]$ varies with the UE position.

Let $\mathbf{G}[k]\in\mathbb{C}^{N\times M}$ and $\mathbf{h}_r^{\mathsf{H}}[k,t]\in\mathbb{C}^{1\times N}$ denote the baseband equivalent frequency-domain channel responses from the BS to the RIS and from the RIS to the UE, respectively, over the $k$-th subcarrier, for $k\in\{1,2,\dots,K_c\}$. The RIS operates by inducing independent phase shifts on the incident electromagnetic waves, and its reflection matrix for phase $\chi\in\{\mathrm{ul},\mathrm{dl}\}$ can be expressed as
\begin{equation}
\boldsymbol{\Phi}_\chi(t)=\mathrm{diag}\!\left(\beta_{\chi,1}e^{j\theta_{\chi,1}(t)},\dots,\beta_{\chi,N}e^{j\theta_{\chi,N}(t)}\right),
\end{equation}
where $\theta_{\chi,n}(t)\in[0,2\pi)$ and $\beta_{\chi,n}\in[0,1]$ represent the phase shift and the amplitude reflection coefficient of the $n$-th RIS element, respectively. For an ideal lossless RIS, it is assumed that $\beta_{\chi,n}=1, \ \forall n$

Under the assumption of TDD operation, channel reciprocity holds within the channel coherence time~\cite{yang2020ofdm}. Consequently, the effective wideband cascaded channels for the downlink (DL) and uplink (UL) phases on the $k$-th subcarrier are given by
\begin{equation}
\mathbf{h}^{\mathsf{H}}_{\mathrm{eff,dl}}[k,t]=\mathbf{h}^{\mathsf{H}}_r[k,t]\,\boldsymbol{\Phi}_{\mathrm{dl}}(t)\,\mathbf{G}[k]
\end{equation}
and
\begin{equation}
\mathbf{h}_{\mathrm{eff,ul}}[k,t]=\left(\mathbf{h}^{\mathsf{H}}_{\mathrm{eff,dl}}[k,t]\right)^{T}=\mathbf{G}^{T}[k]\,\boldsymbol{\Phi}_{\mathrm{ul}}(t)\,\mathbf{h}^{*}_r[k,t],
\end{equation}
respectively.

\subsection{Downlink transmission phase}
Let $\tau_{dl}$ denote the normalized time fraction allocated for DL transmission within a coherence block, where the TDD constraint necessitates $\tau_{dl} + \tau_{ul} \leq 1$. During this phase, the BS transmits independent data symbols $s_{dl}[k] \in \mathcal{S}_{16}$ across the $K_c$ subcarriers, where $\mathcal{S}_{16}$ denotes the 16-QAM constellation set normalized such that $\mathbb{E}[\vert{}s_{dl}[k]\vert{}^2] = 1$.

The BS applies a frequency-dependent linear precoding vector $\mathbf{w}[k] \in \mathbb{C}^{M \times 1}$. The total transmit power across all subcarriers is bounded by $P_{\text{BS}}$, yielding the constraint $\sum_{k=1}^{K_c} \Vert{}\mathbf{w}[k]\Vert{}^2 \leq P_{\text{BS}}$. After cyclic prefix (CP) removal and fast Fourier transform (FFT) processing at the receiver, the baseband received signal at the UE on the $k$-th subcarrier is expressed as~in~\cite{9915474}
\begin{align}
    y_{dl}[k] = \mathbf{h}_{r}^{\mathsf{H}}[k] \mathbf{\Phi}_{dl} \mathbf{G}[k] \mathbf{w}[k] s_{dl}[k] + n_{dl}[k],
\end{align}
where $n_{dl}[k] \sim \mathcal{CN}(0, \sigma^2_{dl})$ is the additive white Gaussian noise (AWGN) at the UE. The corresponding SNR is formulated as
\begin{align}
    \gamma_{dl}[k] = \frac{\vert{}\mathbf{h}_{r}^{\mathsf{H}}[k] \mathbf{\Phi}_{dl} \mathbf{G}[k] \mathbf{w}[k]\vert{}^2}{\sigma^2_{dl}}.
\end{align}

\subsection{Uplink transmission phase and channel modeling}
During the UL time fraction $\tau_{ul}$, the UE transmits symbols $s_{ul}[k] \in \mathcal{S}_{16}$ subject to a total power constraint $P_{\text{UE}}$. Let $p_{ue}[k]$ denote the transmit power allocated to the $k$-th subcarrier, satisfying $\sum_{k=1}^{K_c} p_{ue}[k] \leq P_{\text{UE}}$. The baseband signal vector received at the $M$ antennas of the BS is formulated as
\begin{align}
    \mathbf{y}_{ul}[k] = \mathbf{G}^T[k] \mathbf{\Phi}_{ul} \mathbf{h}_{r}^*[k] \sqrt{p_{ue}[k]} s_{ul}[k] + \mathbf{n}_{ul}[k],
\end{align}
where $\mathbf{n}_{ul}[k] \sim \mathcal{CN}(\mathbf{0}, \sigma^2_{ul} \mathbf{I}_M)$ represents the AWGN vector at the BS array. To decode the transmitted symbols, the BS employs a linear receive combining vector $\mathbf{v}[k] \in \mathbb{C}^{M \times 1}$, yielding the estimated symbol $\hat{s}_{ul}[k] = \mathbf{v}^{\mathsf{H}}[k] \mathbf{y}_{ul}[k]$. The post-combining SNR at the BS on the $k$-th subcarrier is
\begin{align}
    \gamma_{ul}[k] = \frac{\vert{}\mathbf{v}^{\mathsf{H}}[k] \mathbf{G}^T[k] \mathbf{\Phi}_{ul} \mathbf{h}_{r}^*[k]\vert{}^2 p_{ue}[k]}{\Vert{}\mathbf{v}[k]\Vert{}^2 \sigma^2_{ul}}.
\end{align}




The channel is not modelled statistically: every rate reported in this work is obtained by ray tracing the configured surface in a digital twin of an urban street canyon built.

The electromagnetic properties of the ground, the building tops and the walls follow the corresponding ITU-R recommendation~\cite{itu2040}, and the BS array uses the 3GPP \texttt{tr38901} element pattern~\cite{etsi38901}. The RIS is mounted well above the receiver height, as given in Table~\ref{tab:scene}. That vertical offset is the source of the near/far asymmetry exploited throughout the paper: the angular rate of the RIS-to-UE direction, for a fixed ground speed, grows sharply as the UE approaches the surface.

\subsection{Beam-tracking formulation}
At control instant $t$ the controller has access to the $K$ most recent UE positions,
\begin{equation}
\mathcal{W}(t)=\big\{\mathbf{p}(t-K+1),\dots,\mathbf{p}(t-1),\mathbf{p}(t)\big\},
\end{equation}
and must emit a phase vector $\boldsymbol{\phi}(t)=[\phi_1(t),\dots,\phi_N(t)]$ that will be applied to the surface for the interval during which the UE occupies $\mathbf{p}(t+H)$, with $H\geq1$ the prediction horizon in control steps. The objective is
\begin{equation}\label{eq:objective}
\boldsymbol{\phi}^\star(t)=\arg\max_{\boldsymbol{\phi}\in[-\pi,\pi]^N}\ \mathbb{E}\Big[R\big(\boldsymbol{\phi},\mathbf{p}(t+H)\big)\ \Big|\ \mathcal{W}(t)\Big],
\end{equation}
where $R(\cdot)$ is the achievable rate of the cascaded link. Throughout this work $K=10$ and $H=1$, so the observation spans roughly $100$~m of travelled road and the profile is judged approximately $10$~m ahead of the last observed position. Three properties of this formulation are worth stating explicitly.

\begin{enumerate}
\item The scoring position is not observable. The future position $\mathbf{p}(t+H)$ is never included in the observation, since the window contains only the current and past positions of the UE. The expectation in~\eqref{eq:objective} is therefore over genuinely unresolved motion: speed drift, lane geometry, and at intersections the turn decision itself.
\item The horizon is a modeling parameter, not a fixed property of the hardware. It represents the aggregate latency between the measurement that produces the window and the instant the surface carries the new profile: channel estimation, feedback, inference and reconfiguration. $H=1$ with $T_s=1$~s is the one-step case reported here.
\item The task is a contextual bandit, not a sequential-credit problem. The phases applied at $t$ do not influence where the vehicle drives next, so the action at $t$ affects the reward at $t$ and no other instant.
\end{enumerate}

\section{RL-based beamtracking approaches}\label{S:BeamTracking}
\begin{figure}
    \centering
    \includegraphics[width=0.95\linewidth]{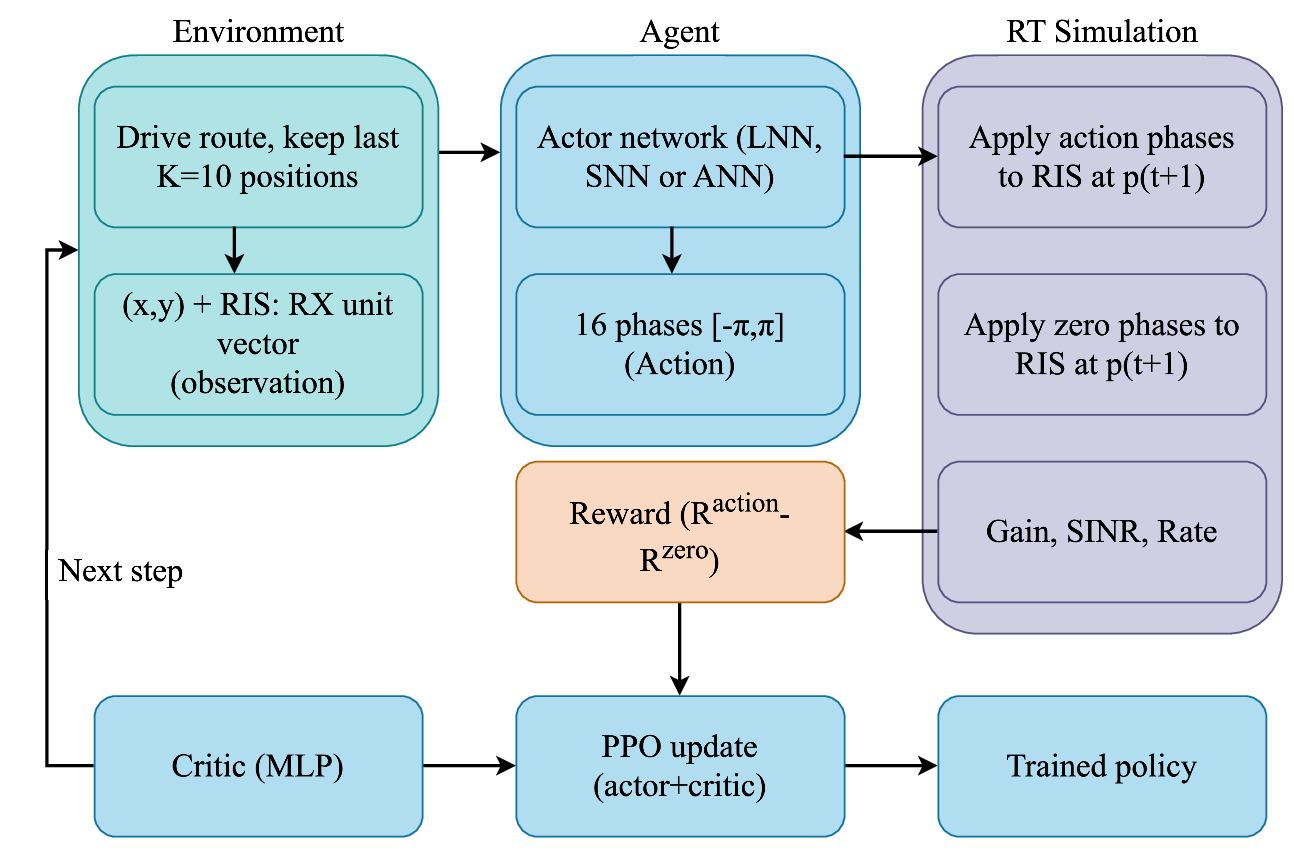}
    \caption{Reinforcement learning workflow diagram.}
    \label{fig:RL_arch}
\end{figure}
This section presents the developed RL-based beamtracking approaches. An overview of the components of the system and their specific roles is presented in~Table~\ref{tab:components}.

\begin{table}[t]      
    \centering
    \caption{System components and their roles.}
    \label{tab:components}
    \begin{tabularx}{\linewidth}{l X}
        \toprule
        \textbf{Component} & \textbf{Role in the system} \\
        \midrule
        RT simulation & 
            Ground-truth physical channel; evaluates each RIS configuration \\
        Environment &
            Defines observation/action/reward; orchestrates the loop \\
        Agent (PPO) &
            Learns the policy from rewards \\
        SNN actor & {Spiking decision network: window of $K$ positions $\to$ 16 phases} \\
        LNN actor &
            {Liquid (CfC) continuous-time network: window of $K$ positions $\to$ 16 phases} \\
        {ANN actor} &
            {Feed-forward MLP baseline: window of $K$ positions $\to$ 16 phases} \\
        MLP critic &
            Value estimator that stabilizes PPO updates \\
        {Route generator} &
            {Drives the UE along the streets} \\
        Reward/rate model &
            Converts channel $\to$ {SNR} $\to$ rate; rewards the improvement \\
        \bottomrule
    \end{tabularx}
\end{table}

As illustrated in~Fig.~\ref{fig:RL_arch}, the framework is a closed RL loop in which a learning agent controls a RIS inside a physically accurate ray-tracing simulation of an urban street. 

\subsection{Observation}\label{sec:obs}
The observation is the window $\mathcal{W}(t)$ containing the $K$ most recent receiver positions, flattened into $K\times5$ values in $[-1,1]$ and ordered from oldest to newest. For each position $\mathbf{p}(t)=(x,y,z)$ in the window, the environment provides the planar coordinates normalized by the map extents, $(x/x_{\max},\,y/y_{\max})$, together with the three-dimensional unit vector pointing from the RIS, located at $\mathbf{p}_{\mathrm{RIS}}$, to that position:
\begin{equation}
\mathbf{u}(t)=\frac{\mathbf{p}(t)-\mathbf{p}_{\mathrm{RIS}}}{\left\|\mathbf{p}(t)-\mathbf{p}_{\mathrm{RIS}}\right\|}.
\end{equation}
Dividing by the distance $\|\mathbf{p}(t)-\mathbf{p}_{\mathrm{RIS}}\|$ removes the range information and keeps only the direction. Providing this direction explicitly is the key design choice in the observation, for two reasons.

It removes a geometric non-uniformity. The optimal phase profile depends only on the direction to the receiver. From raw coordinates alone, the actor would have to recover this direction itself, and the position-to-direction mapping is much steeper close to the surface than far from it. Supplying the direction directly makes the target function comparably smooth across the entire map.

It avoids a wrap-around discontinuity. Encoding the direction as a unit vector rather than as azimuth and elevation angles ensures that neighbouring directions such as $-179^\circ$ and $+179^\circ$, which are only $2^\circ$ apart, are not presented to the network as maximally distant inputs.


\subsection{Action, policy distribution and exploration}\label{sec:action}
The action $\boldsymbol{\phi}=(\phi_1,\dots,\phi_N)\in[-\pi,\pi]^N$ assigns one phase shift $\phi_n$ to each of the $N$ unit cells of the RIS. It is applied to the surface as a discrete phase profile over a $K_w\times K_l$ grid ($N=K_wK_l$), with all cells having the same amplitude. Every actor produces the mean of this action through the same bounded readout,
\begin{equation}\label{eq:readout}
\boldsymbol{\mu}_\theta(\mathbf{o})=\pi\tanh\!\big(\mathbf{W}_{\mathrm{out}}\,\boldsymbol{\Psi}_\theta(\mathbf{o})+\mathbf{b}_{\mathrm{out}}\big)\in(-\pi,\pi)^N,
\end{equation}
where $\mathbf{o}$ is the observation, $\theta$ collects the trainable parameters of the actor, and $\boldsymbol{\Psi}_\theta(\cdot)$ denotes the actor body, which maps the observation to a feature vector. The readout is a linear layer, with weight matrix $\mathbf{W}_{\mathrm{out}}$ and bias $\mathbf{b}_{\mathrm{out}}$, that maps these features to one value per unit cell. A $\tanh$ nonlinearity scaled by $\pi$ then squashes each value into $(-\pi,\pi)$. This guarantees that every proposed phase lies in the valid range by construction, so no clipping or wrapping is needed and gradients remain well defined everywhere. The actor body is the \emph{only} component that differs between the three schemes; the readout is shared in form across all of them. {For the SNN, the linear readout is applied at every time step and accumulated by a non-spiking leaky output neuron, which is equivalent to~\eqref{eq:readout} applied to a leaky-weighted sum of the output spikes.}

During training, actions are sampled from a diagonal Gaussian policy centred on this mean,
\begin{equation}
\pi_\theta(\boldsymbol{\phi}\mid\mathbf{o})=\mathcal{N}\Big(\boldsymbol{\mu}_\theta(\mathbf{o}),\ \mathrm{diag}\big(\sigma_1^2,\dots,\sigma_N^2\big)\Big),
\end{equation}
where $\sigma_n$ is the standard deviation of the exploration noise on the phase of cell $n$. The noise is independent across cells, hence the diagonal covariance. Each $\log\sigma_n$ is learned but state-independent, so the exploration width is a single vector of $N$ parameters shared across all positions, rather than a function of the observation. At evaluation time the mean action $\boldsymbol{\phi}=\boldsymbol{\mu}_\theta(\mathbf{o})$ is used without noise, so all reported scores are deterministic.

The initialization $\sigma_n(0)$ can be quantitatively determined. Let $\phi^\star_n$ denote the ideal phase of cell $n$, and write each emitted phase as $\phi_n=\phi^\star_n+\varepsilon_n$, where the errors $\varepsilon_n\sim\mathcal{N}(0,\sigma^2)$ are independent and identically distributed with common standard deviation $\sigma$. The expected fraction of the array's coherent power gain that is retained is then~\cite{mailloux2017}
\begin{equation}\label{eq:phaseerror}
\mathbb{E}\!\left[\frac{1}{N^2}\Big|\sum_{n=1}^{N}e^{\,j\varepsilon_n}\Big|^2\right]=e^{-\sigma^2}+\frac{1-e^{-\sigma^2}}{N},
\end{equation}
where $j$ is the imaginary unit. The left-hand side compares the power of the perturbed array with the ideal value $N^2$, obtained when all $N$ cells add in phase. On the right, the first term is the coherent part that survives the phase errors, and the second is the incoherent residue retained by a finite array, which vanishes as $N$ grows.

\subsection{Reward}\label{sec:reward}
At each step $t$, two ray traces are performed at the future position $\mathbf{p}(t+H)$, where $H$ is the prediction horizon in steps: one with the actor's phases and one with the surface unconfigured. The reward is the resulting gain in achievable rate,
\begin{equation}\label{eq:reward}
r(t)=\kappa\Big(R\big(\boldsymbol{\phi}(t),\mathbf{p}(t+H)\big)-R\big(\mathbf{0},\mathbf{p}(t+H)\big)\Big),
\end{equation}
where $R(\boldsymbol{\phi},\mathbf{p})$ is the achievable rate at position $\mathbf{p}$ when the surface applies phase profile $\boldsymbol{\phi}$, and $\mathbf{0}$ denotes the unconfigured surface with all phases set to zero. The constant $\kappa$ is a fixed scaling factor that brings the reward into a numerically convenient range. The unconfigured surface serves purely as an internal reference that removes the position-dependent part of the rate shared by all actions.

In proximal policy optimization (PPO), the policy is updated using the advantage, i.e., the reward minus a baseline that estimates what reward is typical in the current state $\mathbf{o}$. Because the achievable gain varies by more than three orders of magnitude across the map, this baseline must depend on position; otherwise, the advantage reflects where the receiver is rather than what the phases achieved. We consider two baselines: a learned multi-layer perceptron (MLP) critic that estimates the expected reward $\mathbb{E}[r\mid \mathbf{o}]$, and a fixed formula that subtracts a prescribed fraction of the locally achievable headroom, i.e., the maximum gain available at that position. 

\subsection{Agent, critic and training procedure}\label{sec:training}
The agent is a PPO learner~\cite{schulman2017ppo} with an actor-critic structure. The actor is the decision-maker: it maps the observation $\mathbf{o}(t)$ to the mean phase profile of~\eqref{eq:readout}, and it is the only part deployed at inference time. Three alternative actors are implemented and compared, namely an LNN, an SNN and an ANN. The critic is a conventional MLP that is identical for the three actors, so that any measured difference comes from the actor and not from the value function. It reads the flattened observation $\mathbf{o}\in[-1,1]^{KF}$, with $F$ features per position, and returns a scalar value estimate
\begin{equation}\label{eq:critic}
V_\psi(\mathbf{o})=\mathbf{w}_v^{T}\,\mathrm{ReLU}\!\Big(\mathbf{W}_{c,2}\,\mathrm{ReLU}\big(\mathbf{W}_{c,1}\mathbf{o}+\mathbf{b}_{c,1}\big)+\mathbf{b}_{c,2}\Big)+b_v,
\end{equation}
where $\mathrm{ReLU}(u)=\max(0,u)$~\cite{nair2010relu} is applied element-wise, $\psi$ collects the critic parameters, and the two hidden layers have $128$ and $64$ units, respectively. The critic runs in a single forward pass with no temporal unrolling.

Because the task is a contextual bandit, the discount factor and the generalized advantage estimation parameter~\cite{schulman2016gae} are both set to zero, $\gamma=\lambda=0$. As a result, the advantage of sample $i$ reduces to the reward minus the critic's prediction,
\begin{equation}\label{eq:advantage}
\hat{A}_i=\tilde{r}_i-V_\psi(\mathbf{o}_i),
\end{equation}
where $\tilde{r}_i$ is the reward of~\eqref{eq:reward} divided by its running standard deviation. This is the classical baseline construction of~\cite{williams1992reinforce,sutton2018rl}: since $V_\psi$ depends only on the observation, it leaves the expected policy gradient unchanged and only reduces its variance.

The advantages are standardized within each minibatch of $M_b$ samples, and the loss minimized over the minibatch is the clipped PPO objective~\cite{schulman2017ppo} with value and entropy terms,
\begin{multline}\label{eq:ppo}
\mathcal{L}(\theta,\psi)=-\frac{1}{M_b}\sum_{i}\min\!\big(\rho_i\hat{A}_i,\ \mathrm{clip}(\rho_i,1-\epsilon,1+\epsilon)\hat{A}_i\big)\\
+\frac{c_v}{M_b}\sum_{i}\big(V_\psi(\mathbf{o}_i)-\tilde{r}_i\big)^2
-\frac{c_e}{M_b}\sum_i\mathcal{H}\big[\pi_\theta(\cdot\mid\mathbf{o}_i)\big],
\end{multline}
where $\rho_i=\pi_\theta(\boldsymbol{\phi}_i\mid\mathbf{o}_i)/\pi_{\theta_{\mathrm{old}}}(\boldsymbol{\phi}_i\mid\mathbf{o}_i)$ is the probability ratio between the current and the data-collecting policy, $\epsilon$ is the clipping range, $\mathcal{H}[\cdot]$ is the entropy of the Gaussian policy, and $c_v$ and $c_e$ weight the value and entropy terms.

Algorithm~\ref{alg:train} summarizes the training procedure, while Algorithm~\ref{alg:actor} gives the forward pass of the three actors, which share the input and the output and differ only in the body between them. The rest of this section articulates the three investigated actors. Section~\ref{S:LRL} details the actor of the liquid reinforcement learning (LRL) scheme, Section~\ref{S:SRL} that of the spiking reinforcement learning (SRL) scheme, and Section~\ref{S:ARL} that of the ANN-based reinforcement learning (ARL) scheme, which serves as the conventional baseline.

\begin{algorithm}[t]
\caption{RIS phase-control training loop}
\label{alg:train}
\begin{algorithmic}[1]
\Require fixed scene $\mathcal{S}$ (TX, RIS, buildings); actor $\pi_\theta$ and critic $V_\psi$; window $K$, horizon $H$, episode length $L$; scale $\kappa=10^{3}$
\State Load $\mathcal{S}$; place the TX and the $4\times4$ RIS at fixed coordinates
\State Initialize $\theta,\psi$, $\sigma_n\gets0.3$; empty buffer $\mathcal{B}$
\While{fewer than $N_{\text{steps}}$ steps have been taken}
    \State Generate a route $\{\mathbf{p}(0),\dots,\mathbf{p}(L+H-1)\}$ with the mobility model
    \For{$t=0$ \textbf{to} $L-1$}
        \State $\mathbf{o}(t)\gets$ features of $\mathcal{W}(t)$ \Comment{$p(t{+}H)$ never observed}
        \State $\boldsymbol{\phi}(t)\sim\mathcal{N}\big(\boldsymbol{\mu}_\theta(\mathbf{o}(t)),\,\mathrm{diag}(\sigma_1^2,\dots,\sigma_N^2)\big)$
        \State $R^{\text{act}}\gets$ \Call{DataRate}{$\mathcal{S},\boldsymbol{\phi}(t),\mathbf{p}(t+H)$}
        \State $R^{\text{zero}}\gets$ \Call{DataRate}{$\mathcal{S},\mathbf{0},\mathbf{p}(t+H)$}
        \State $r(t)\gets\kappa\,(R^{\text{act}}-R^{\text{zero}})$
        \State Store $(\mathbf{o}(t),\boldsymbol{\phi}(t),r(t))$ in $\mathcal{B}$
        \If{$|\mathcal{B}|=n_{\text{rollout}}$}
            \State Normalize rewards; compute $\hat{A}_i$ by~\eqref{eq:advantage}
            \State Minimize~\eqref{eq:ppo} over $\theta,\psi$ for $10$ epochs
            \State Clear $\mathcal{B}$
        \EndIf
    \EndFor
\EndWhile
\State \Return deterministic actor $\boldsymbol{\mu}_\theta$
\Statex
\Function{DataRate}{$\mathcal{S},\boldsymbol{\phi},\mathbf{p}$}
    \State Set RIS profile $\gets\boldsymbol{\phi}$; place the UE at $\mathbf{p}$
    \State $(a,\tau)\gets$ \Call{RayTrace}{$\mathcal{S}$, RIS paths only}
    \State $\bar{g}\gets$ mean of $|H_f(a,\tau)|^2$ over antenna pairs
    \State \Return $\log_2\!\big(1+\max(\bar{g},\delta)/(\sigma_{dl}^2+\delta)\big)$
\EndFunction
\end{algorithmic}
\end{algorithm}

\begin{algorithm}[t]
\caption{Actor forward pass $\boldsymbol{\mu}_\theta(\mathbf{o})$}
\label{alg:actor}
\begin{algorithmic}[1]
\Require observation $\mathbf{o}\in[-1,1]^{KF}$; readout $\mathbf{W}_{\mathrm{out}},\mathbf{b}_{\mathrm{out}}$
\If{ANN actor}
    \State $\mathbf{y}\gets\mathbf{W}_{\mathrm{out}}\,\mathrm{ReLU}\big(\mathbf{W}_2\,\mathrm{ReLU}(\mathbf{W}_1\mathbf{o}+\mathbf{b}_1)+\mathbf{b}_2\big)+\mathbf{b}_{\mathrm{out}}$
\Else \Comment{LNN: CfC cells; SNN: LIF layers}
    \State Split $\mathbf{o}$ into $\mathbf{x}_1,\dots,\mathbf{x}_K\in\mathbb{R}^F$, oldest first
    \State Initialize the layer states $\mathbf{c}^{(1)}_0,\mathbf{c}^{(2)}_0$ (and $\mathbf{u}^{\mathrm{out}}_0$) to zero
    \For{$m=1$ \textbf{to} $K$}
        \State $\mathbf{z}^{(1)}_m,\mathbf{c}^{(1)}_m\gets\mathrm{C}_1(\mathbf{x}_m,\mathbf{c}^{(1)}_{m-1})$
        \State $\mathbf{z}^{(2)}_m,\mathbf{c}^{(2)}_m\gets\mathrm{C}_2(\mathbf{z}^{(1)}_m,\mathbf{c}^{(2)}_{m-1})$
        \If{SNN actor}
            \State $\mathbf{u}^{\mathrm{out}}_m\gets\beta_{\mathrm{o}}\mathbf{u}^{\mathrm{out}}_{m-1}+\mathbf{W}_{\mathrm{out}}\mathbf{z}^{(2)}_m+\mathbf{b}_{\mathrm{out}}$
        \EndIf
    \EndFor
    \State $\mathbf{y}\gets\begin{cases}\mathbf{u}^{\mathrm{out}}_K, & \text{SNN actor}\\ \mathbf{W}_{\mathrm{out}}\mathbf{z}^{(2)}_K+\mathbf{b}_{\mathrm{out}}, & \text{LNN actor}\end{cases}$
\EndIf
\State \Return $\pi\tanh(\mathbf{y})$
\end{algorithmic}
\end{algorithm}

\begin{figure*}
    \centering
    \includegraphics[width=\linewidth]{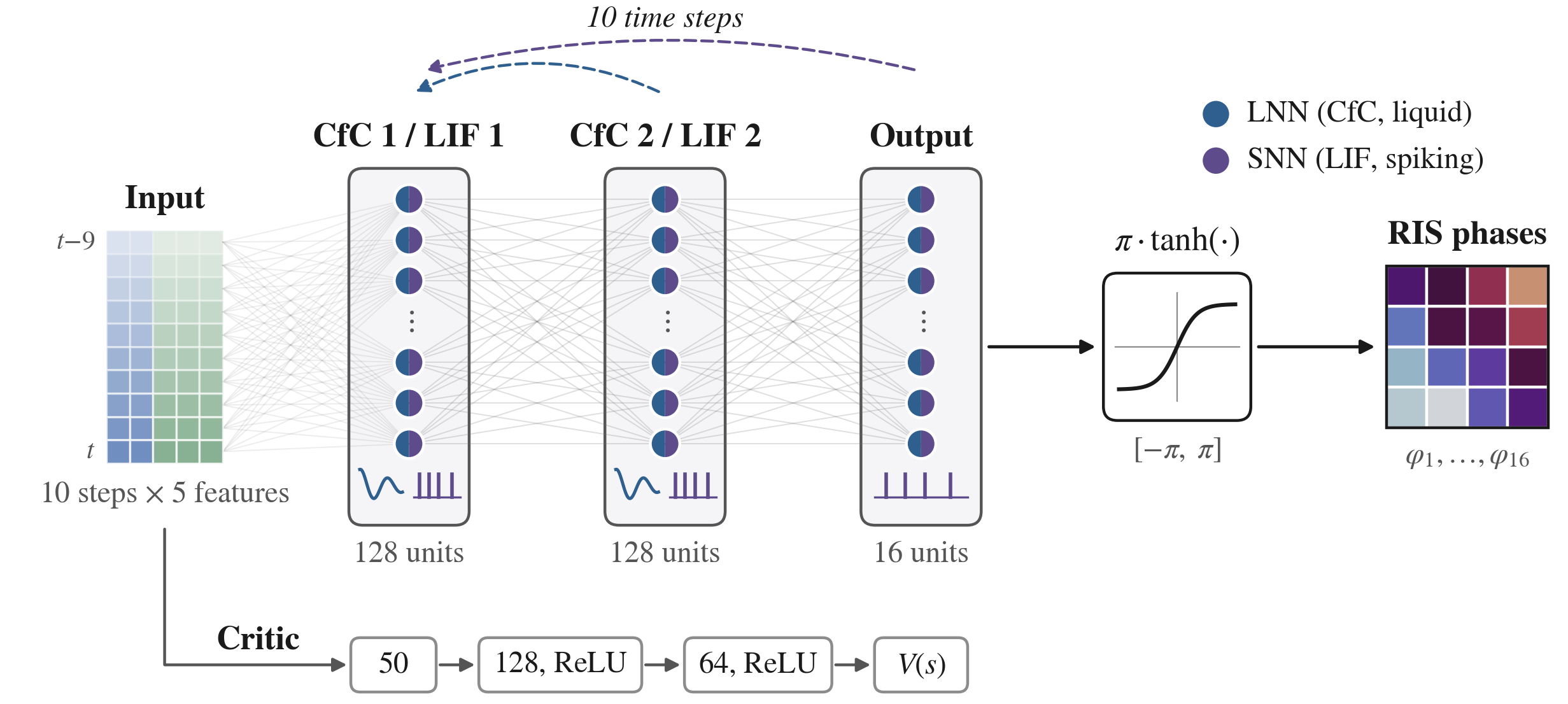 }
    \caption{LNN/SNN architecture.}
    \label{fig:arch_merged}
\end{figure*}

\subsection{Liquid reinforcement learning based scheme} \label{S:LRL}
As shown in Fig.~\ref{fig:arch_merged}, the LNN actor consists of two stacked closed-form continuous-time (CfC) layers~\cite{hasani2022cfc} of $D$ units each, followed by the readout of~\eqref{eq:readout}. CfC networks originate from liquid time-constant (LTC) networks~\cite{hasani2021ltc}, whose hidden state $\mathbf{x}(t_c)$ obeys the ordinary differential equation
\begin{multline}\label{eq:ltc}
\frac{d\mathbf{x}(t_c)}{dt_c}=-\Big[\frac{1}{\tau_c}+f\big(\mathbf{x}(t_c),\mathbf{I}(t_c);\theta\big)\Big]\odot\mathbf{x}(t_c)\\
+f\big(\mathbf{x}(t_c),\mathbf{I}(t_c);\theta\big)\odot\mathbf{A},
\end{multline}
where $\mathbf{I}(t_c)$ is the input, $\tau_c$ is a time constant, $\mathbf{A}$ is a bias vector and $f(\cdot;\theta)$ is a neural network. Since $f$ appears in the decay term, the effective time constant of every neuron depends on the input, which is the origin of the term \emph{liquid}. Solving~\eqref{eq:ltc} normally requires a numerical ODE solver. The CfC formulation instead approximates its solution in closed form~\cite{hasani2022cfc} as
\begin{multline}\label{eq:cfc_closed}
\mathbf{x}(t_c)=\mathrm{sig}\big(-f(\mathbf{x},\mathbf{I};\theta_f)\,t_c\big)\odot g(\mathbf{x},\mathbf{I};\theta_g)\\
+\big[1-\mathrm{sig}\big(-f(\mathbf{x},\mathbf{I};\theta_f)\,t_c\big)\big]\odot h(\mathbf{x},\mathbf{I};\theta_h),
\end{multline}
where $\mathrm{sig}(u)=1/(1+e^{-u})$ is the logistic sigmoid and $f$, $g$ and $h$ are learned heads. The sigmoidal time gate thus interpolates between two learned targets at a rate set by the input.

In the implemented actor, which follows the reference implementation of~\cite{hasani2022cfc,lechner2020ncp}, the window is presented as a sequence, one position per step, with a time increment $\Delta t$ between consecutive positions. For layer $\ell\in\{1,2\}$ with input $\mathbf{x}^{(\ell)}_m$ at step $m$, where $\mathbf{x}^{(1)}_m$ is the $F$-dimensional feature vector of the $m$-th position and $\mathbf{x}^{(2)}_m=\mathbf{h}^{(1)}_m$, the state is updated as
\begin{align}
\mathbf{z}_m&=\varphi\big(\mathbf{W}_b[\mathbf{x}^{(\ell)}_m;\mathbf{h}^{(\ell)}_{m-1}]+\mathbf{b}_b\big),\label{eq:cfc_backbone}\\
\mathbf{g}_m&=\tanh(\mathbf{W}_g\mathbf{z}_m+\mathbf{b}_g),\\ 
\mathbf{q}_m&=\tanh(\mathbf{W}_q\mathbf{z}_m+\mathbf{b}_q),\\ 
\boldsymbol{\gamma}_m&=\mathrm{sig}\big((\mathbf{W}_a\mathbf{z}_m+\mathbf{b}_a)\,\Delta t+\mathbf{W}_\tau\mathbf{z}_m+\mathbf{b}_\tau\big),\label{eq:cfc_gate}\\
\mathbf{h}^{(\ell)}_m&=\big(\mathbf{1}-\boldsymbol{\gamma}_m\big)\odot\mathbf{g}_m+\boldsymbol{\gamma}_m\odot\mathbf{q}_m,\label{eq:cfc_update}
\end{align}
with $\mathbf{h}^{(\ell)}_0=\mathbf{0}$. Here $[\cdot;\cdot]$ denotes concatenation, \eqref{eq:cfc_backbone} is a shared backbone layer of $D_b$ units with the scaled hyperbolic tangent $\varphi(u)=1.7159\tanh(2u/3)$~\cite{lecun1998efficient}, $\mathbf{g}_m$ and $\mathbf{q}_m$ are the two learned targets, and $\boldsymbol{\gamma}_m$ is the input-dependent time gate of~\eqref{eq:cfc_closed}. The first layer passes its full state sequence to the second, and the final state of the second layer forms the actor body, $\boldsymbol{\Psi}_\theta(\mathbf{o})=\mathbf{h}^{(2)}_K$, which is mapped to the $N$ phases by~\eqref{eq:readout}. Because the gate is recomputed from the current input and state at every step, the LNN can adapt how fast it forgets older positions, for instance after a turn, without a numerical solver.

\subsection{Spiking reinforcement learning based scheme} \label{S:SRL}
The SNN actor, shown in Fig.~\ref{fig:arch_merged}, comprises two hidden layers of $D$ leaky integrate-and-fire (LIF) neurons~\cite{gerstner2014neuronal} followed by a non-spiking leaky output layer, and it is simulated with a discrete-time LIF model~\cite{eshraghian2023training}. As for the LNN, one position of the window is presented at each of the $K$ time steps. For hidden layer $\ell\in\{1,2\}$, the synaptic current, membrane potential and output spikes at step $m$ are
\begin{align}
\mathbf{i}^{(\ell)}_m&=\mathbf{W}_{\mathrm{s},\ell}\,\mathbf{x}^{(\ell)}_m+\mathbf{b}_{\mathrm{s},\ell},\label{eq:lif_current}\\
\mathbf{u}^{(\ell)}_m&=\boldsymbol{\beta}^{(\ell)}\odot\mathbf{u}^{(\ell)}_{m-1}+\mathbf{i}^{(\ell)}_m-\mathbf{s}^{(\ell)}_{m-1}\odot\boldsymbol{\vartheta}^{(\ell)},\label{eq:lif_mem}\\
\mathbf{s}^{(\ell)}_m&=\Theta\big(\mathbf{u}^{(\ell)}_m-\boldsymbol{\vartheta}^{(\ell)}\big),\label{eq:lif_spike}
\end{align}
where $\mathbf{x}^{(1)}_m$ is the feature vector of the $m$-th position, $\mathbf{x}^{(2)}_m=\mathbf{s}^{(1)}_m$, $\boldsymbol{\beta}^{(\ell)}\in[0,1]^D$ is the per-neuron membrane decay, $\boldsymbol{\vartheta}^{(\ell)}$ is the per-neuron firing threshold, $\Theta(\cdot)$ is the Heaviside step function, and $\mathbf{u}^{(\ell)}_0=\mathbf{s}^{(\ell)}_0=\mathbf{0}$. The last term in~\eqref{eq:lif_mem} is a reset by subtraction: when a neuron fires, its threshold is removed from its membrane potential at the next step. The decays $\boldsymbol{\beta}^{(\ell)}$ are learned, while the thresholds are drawn uniformly in $(0,1)$ at initialization and kept fixed.

The output layer integrates the readout of the second layer's spikes without firing or resetting,
\begin{equation}\label{eq:lif_out}
\mathbf{u}^{\mathrm{out}}_m=\beta_{\mathrm{o}}\,\mathbf{u}^{\mathrm{out}}_{m-1}+\mathbf{W}_{\mathrm{out}}\mathbf{s}^{(2)}_m+\mathbf{b}_{\mathrm{out}},
\end{equation}
with a single learned decay $\beta_{\mathrm{o}}$, and the phases are read from its final membrane potential, $\boldsymbol{\mu}_\theta(\mathbf{o})=\pi\tanh(\mathbf{u}^{\mathrm{out}}_K)$. Unrolling~\eqref{eq:lif_out} gives
\begin{equation}\label{eq:lif_unroll}
\mathbf{u}^{\mathrm{out}}_K=\mathbf{W}_{\mathrm{out}}\sum_{m=1}^{K}\beta_{\mathrm{o}}^{K-m}\mathbf{s}^{(2)}_m+\mathbf{b}_{\mathrm{out}}\sum_{m=1}^{K}\beta_{\mathrm{o}}^{K-m},
\end{equation}
i.e., the readout of~\eqref{eq:readout} applied to a leaky, recency-weighted sum of the output spikes.

The spike function~\eqref{eq:lif_spike} has zero derivative almost everywhere, so the network is trained with surrogate gradients~\cite{neftci2019surrogate}. In the backward pass, the derivative of the Heaviside function is replaced by that of a fast sigmoid~\cite{zenke2018superspike},
\begin{equation}\label{eq:surrogate}
\frac{\partial\mathbf{s}^{(\ell)}_m}{\partial\mathbf{u}^{(\ell)}_m}\approx\frac{1}{\big(1+k_s\,|\mathbf{u}^{(\ell)}_m-\boldsymbol{\vartheta}^{(\ell)}|\big)^2},
\end{equation}
applied element-wise, with slope $k_s$.

\subsection{ANN-based reinforcement learning scheme} \label{S:ARL}
The ANN actor is a conventional feed-forward MLP~\cite{Goodfellow2017b} that serves as the non-temporal baseline. It has the same layer widths as the SNN, with ReLU activations in place of the LIF neurons, so that a difference in performance can be attributed to the neuron model rather than to the network size. It reads the whole flattened window at once, without any temporal unrolling,
\begin{align}
\mathbf{a}_1&=\mathrm{ReLU}\big(\mathbf{W}_1\mathbf{o}+\mathbf{b}_1\big),\\
\boldsymbol{\Psi}_\theta(\mathbf{o})&=\mathrm{ReLU}\big(\mathbf{W}_2\mathbf{a}_1+\mathbf{b}_2\big),
\end{align}
with $\mathbf{W}_1\in\mathbb{R}^{D\times KF}$ and $\mathbf{W}_2\in\mathbb{R}^{D\times D}$, and the phases are obtained by the readout of~\eqref{eq:readout}. Since the window enters as a single vector, any temporal structure has to be inferred from the positions of the features within that vector, whereas the LNN and SNN process the positions in their order of arrival.

All three actors are trained within the same PPO loop, with the same critic, reward, exploration width and route distribution, so that the comparison isolates the effect of the actor architecture.

\subsection{Complexity analysis}\label{sec:complexity}
{This subsection analyzes the computational cost of the three actors and of the training procedure. The actor is the critical component, since only the actor is deployed and it has to issue a new phase profile at every control instant. The cost is measured as the number of multiply-accumulate (MAC) operations of one forward pass, with $D$ the hidden width, $D_b$ the CfC backbone width, $F$ the number of features per position, $K$ the window length and $N$ the number of RIS elements (Tables~\ref{tab:scene} and~\ref{tab:learning}); element-wise operations, which are linear in $D$, are omitted.

The ANN actor processes the flattened window in a single pass through $\mathbf{W}_1\in\mathbb{R}^{D\times KF}$, $\mathbf{W}_2\in\mathbb{R}^{D\times D}$ and the readout, so that
\begin{equation}\label{eq:cx_ann}
\mathcal{C}_{\mathrm{a}}^{\mathrm{ANN}}=\mathcal{O}\big(KFD+D^2+DN\big).
\end{equation}
The SNN actor applies~\eqref{eq:lif_current} in both hidden layers and the readout of~\eqref{eq:lif_out} at each of the $K$ steps, which gives
\begin{equation}\label{eq:cx_snn}
\mathcal{C}_{\mathrm{a}}^{\mathrm{SNN}}=\mathcal{O}\big(K(FD+D^2+DN)\big).
\end{equation}
Since the inputs of $\mathbf{W}_{\mathrm{s},2}$ and $\mathbf{W}_{\mathrm{out}}$ are binary spikes, these products reduce to accumulations of the columns selected by the active neurons, so on event-driven hardware their cost scales with the number of spikes rather than with $D^2$ and $DN$. At each step, each CfC layer of the LNN actor evaluates the backbone~\eqref{eq:cfc_backbone} on the concatenation of its input and its state, followed by the four heads of width $D$, namely those of $\mathbf{g}_m$ and $\mathbf{q}_m$ and the two linear maps inside~\eqref{eq:cfc_gate}, while the readout is applied only once to $\mathbf{h}^{(2)}_K$. Hence,
\begin{align}\label{eq:cx_lnn}
\mathcal{C}_{\mathrm{a}}^{\mathrm{LNN}}&=\mathcal{O}\Big(K\big[(F+D)D_b+2DD_b+8DD_b\big]+DN\Big)\nonumber\\
&=\mathcal{O}\big(KD^2\big)\quad\text{for } D_b=D.
\end{align}
The SNN and the LNN therefore share the same asymptotic order, $\mathcal{O}(KD^2)$, which is $K$ times that of the ANN. For the values of Table~\ref{tab:learning}, \eqref{eq:cx_ann}--\eqref{eq:cx_lnn} amount to approximately $2.5\cdot10^{4}$, $1.9\cdot10^{5}$ and $1.8\cdot10^{6}$ MACs per decision for the ANN, SNN and LNN, respectively. In addition, the $K$ steps of the SNN and the LNN must be evaluated sequentially, because each depends on the state left by the previous one, whereas the single pass of the ANN can be fully parallelized; the memory required by the recurrent state is only $\mathcal{O}(D)$ per layer.

Regarding training, let $\mathcal{C}_{\mathrm{c}}=\mathcal{O}(KFD+D^2)$ denote the forward cost of the critic in~\eqref{eq:critic} and $\mathcal{C}_{\mathrm{RT}}$ the cost of one ray trace. Each environment step of Algorithm~\ref{alg:train} requires two ray traces, one for the proposed and one for the all-zero profile, and one actor forward pass to sample the action, while every stored sample is revisited in $n_{\mathrm{ep}}=10$ epochs of forward and backward passes. Taking the backward pass to cost a constant multiple of the forward pass, the complexity of Algorithm~\ref{alg:train} is
\begin{equation}\label{eq:cx_train}
\mathcal{O}\Big(N_{\text{steps}}\big[\,2\,\mathcal{C}_{\mathrm{RT}}+(1+n_{\mathrm{ep}})(\mathcal{C}_{\mathrm{a}}+\mathcal{C}_{\mathrm{c}})\big]\Big).
\end{equation}
For the SNN and the LNN, the backward pass is computed through time over the $K$ steps, which additionally requires storing $\mathcal{O}(KD)$ activations per sample. In practice, $\mathcal{C}_{\mathrm{RT}}$ exceeds $\mathcal{C}_{\mathrm{a}}+\mathcal{C}_{\mathrm{c}}$ by orders of magnitude, so the training time is set by the number of environment steps $N_{\text{steps}}$ rather than by the choice of actor.}
\color{black}

\section{Performance metrics} \label{S:Performance_metrics}
{In order to evaluate the three schemes, we applied multiple different metrics, such as, the assessment of the achievable data rate that each actor delivers along the evaluation routes, how close this rate comes to that of the optimal RIS configuration, and how reliably a given rate is reached.}




\subsection{Average data rate}
{For a phase profile $\boldsymbol{\phi}$ and a UE position $\mathbf{p}$, the ray tracer returns the channel coefficients of all RIS paths between every transmit and receive antenna. The average channel gain $\bar{g}(\boldsymbol{\phi},\mathbf{p})$ is obtained by averaging $|H_f|^2$ over all antenna pairs on a single subcarrier, and the achievable data rate follows from the Shannon capacity as
\begin{align}
  R(\boldsymbol{\phi},\mathbf{p}) =  \log_2 \left( 1 + \frac{\bar{g}(\boldsymbol{\phi},\mathbf{p})}{\sigma_{dl}^2} \right),
  \label{eq:rate}
\end{align}
with the noise power $\sigma_{dl}^2$. In the simulations, the rate is not capped by the modulation order. The average achievable data rate of an actor is its mean over the set $\mathcal{P}$ of evaluation positions,
\begin{align}
  \bar{R} = \frac{1}{|\mathcal{P}|} \sum_{\mathbf{p}(t+H)\in\mathcal{P}} R\big(\boldsymbol{\mu}_\theta(\mathbf{o}(t)),\mathbf{p}(t+H)\big),
  \label{eq:mean_rate}
\end{align}
where each phase profile is computed from the window observed at instant $t$ and scored at the position reached at $t+H$, exactly as during training.

\subsection{Fraction of the optimal data rate}
Since the achievable rate depends strongly on where the UE is, the absolute rate mixes the quality of the phase profile with the geometry. As a reference, the optimal rate $R^\star(\mathbf{p})$ is obtained by applying the analytic focusing-lens phase profile of the ray tracer~\cite{hoydis2024sionnart}, which focuses the RIS reflection from the TX onto the true position $\mathbf{p}$. The fraction of the optimal rate achieved by an actor at position $\mathbf{p}(t+H)$ is
\begin{align}
  \eta(t) = \frac{R\big(\boldsymbol{\mu}_\theta(\mathbf{o}(t)),\mathbf{p}(t+H)\big)}{R^\star\big(\mathbf{p}(t+H)\big)}.
  \label{eq:pct_opt}
\end{align}
Positions at which the RIS cannot reach the UE, i.e., at which $R^\star=0$, are excluded from all statistics.

\subsection{Rate coverage}
To characterize reliability rather than only the average, we report the complementary cumulative distribution of the rate over the evaluation positions, i.e., the share of positions at which an actor reaches at least a threshold $\xi$,
\begin{align}
  P_{\mathrm{cov}}(\xi) = \frac{1}{|\mathcal{P}|}\sum_{\mathbf{p}\in\mathcal{P}}\mathbb{1}\{R\geq \xi\},
  \label{eq:coverage}
\end{align}
where $\mathbb{1}\{\cdot\}$ is the indicator function. The same definition is applied to $\eta$, with $\xi$ expressed as a percentage of the optimal rate. Finally, the win share of an actor is the share of positions at which it achieves the highest rate of the three.}

\section{Numerical Results \& Discussions}\label{S:Results}

\begin{table}[!t]
\renewcommand{\arraystretch}{1.2}
\caption{Scene and signal parameters}
\label{tab:scene}
\centering
\begin{tabular}{ll}
\hline
\textbf{Quantity} & \textbf{Value}\\
\hline
Carrier frequency & $3.5$~GHz (sub-6~GHz band)\\
Transmitter position & $(-32,10,32)$~m\\
BS array & $8\times2$ planar, \texttt{tr38901}, dual (V/H) pol.\\
RIS position & $(32,-9,32)$~m, oriented to $(-5,30,17)$\\
RIS height & $32$~m above ground ($27$~m above the UE)\\
RIS array $K_w\times K_l$ & $4\times4$, i.e., $N=16$ cells, uniform amplitude profile\\
UE array & $8\times8$ planar, dipole, cross pol.\\
UE height & $5$~m (fixed)\\
Map bounds & $|x|\leq80$~m, $|y|\leq50$~m\\
Ray tracing & max depth $2$, $10^6$ samples, $5$ paths\\
Noise power & $-100$ dbm\\
\hline
\end{tabular}
\end{table}

\begin{table}[!t]
\renewcommand{\arraystretch}{1.2}
\caption{Learning and actor parameters}
\label{tab:learning}
\centering
\begin{tabular}{ll}
\hline
\textbf{Quantity} & \textbf{Value}\\
\hline
Observation window length $K$ & $10$\\
Features per position $F$ & $5$\\
Hidden width of the actors $D$ (LNN, SNN, ANN) & $128$\\
CfC backbone width $D_b$ & $128$\\
CfC time increment $\Delta t$ & $1$\\
Surrogate-gradient slope $k_s$ (SNN) & $25$\\
Reward scaling $\kappa$ & $10^3$\\
\hline
\end{tabular}
\end{table}

\begin{figure}
    \centering
    \includegraphics[width=\linewidth]{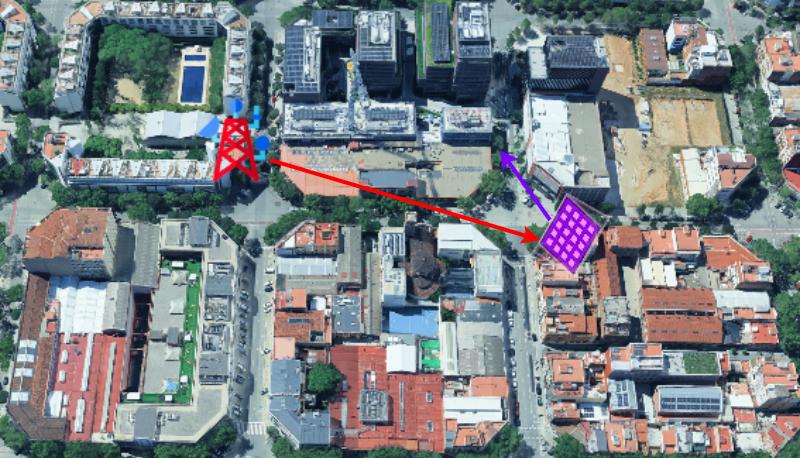}
    \caption{{Top view of the simulated street-canyon scene.}}
    \label{fig:realMap}
\end{figure}
{The simulated scene is the street canyon of~\cite{hoydis2022sionna,hoydis2024sionnart}, depicted in Fig.~\ref{fig:realMap}, with the geometry and signal parameters of Table~\ref{tab:scene}, while the learning and actor parameters are listed in Table~\ref{tab:learning}. The buildings leave an avenue along $y\approx0$ and two side streets at $x\approx\pm24$~m. The TX is placed on the west side of the scene at $(-32,10,32)$~m, and the RIS, a $4\times4$ panel, is placed $32$~m above ground at $(32,-9,32)$~m on the east side. Routes are restricted to the part of the street network that the RIS actually reaches, namely the avenue for $-80\leq x\leq50$~m and the eastern side street for $-20\leq y\leq50$~m. In this scene, the optimal phase profile depends only on the direction to the receiver (Section~\ref{sec:obs}): profiles computed at $20$~m and at $160$~m along the same direction agree to within $0.01$~rad, whereas two unrelated profiles differ by $1.81$~rad on average.

The UE is a vehicle driven along these streets with a time step of $T_s=1$~s. It keeps a lane offset of up to $\pm2$~m from the street centreline, drawn once per route. Its speed follows a mean-reverting random drift,
\begin{equation}
v(t+1)=\mathrm{clip}\Big(v(t)+0.3\big(\bar{v}-v(t)\big)+\nu(t),\ v_{\min},\ v_{\max}\Big),
\end{equation}
with $\bar{v}=10$~m/s, $v_{\min}=5$~m/s, $v_{\max}=15$~m/s and $\nu(t)\sim\mathcal{N}(0,1.5^2)$, so that the speed varies smoothly rather than jittering around a constant. 
The simulations were executed on a system running Ubuntu OS with an Intel(R) Core(TM) Ultra $7$ $265$ CPU and an Nvidia $3080$ GPU. 

Regarding the initialization of the exploration width (Section~\ref{sec:action}), from~\eqref{eq:phaseerror} with $N=16$, the common library default of $\sigma=1.0$~rad preserves only $0.41$ of the gain achievable by the actor's own mean phases. Every early reward thus evaluates a heavily scrambled beam, and the learning signal is dominated by exploration noise rather than by the quality of the proposed profile. With $\sigma_n(0)=0.3$~rad, $0.92$ of the gain is preserved while still allowing meaningful exploration. The same value is used for all three actors, keeping the comparison fair.
}

\begin{figure*}[!t] 
  \centering
  \subfloat[Win map based on the highest data-rate]{%
    \includegraphics[width=0.49\textwidth]{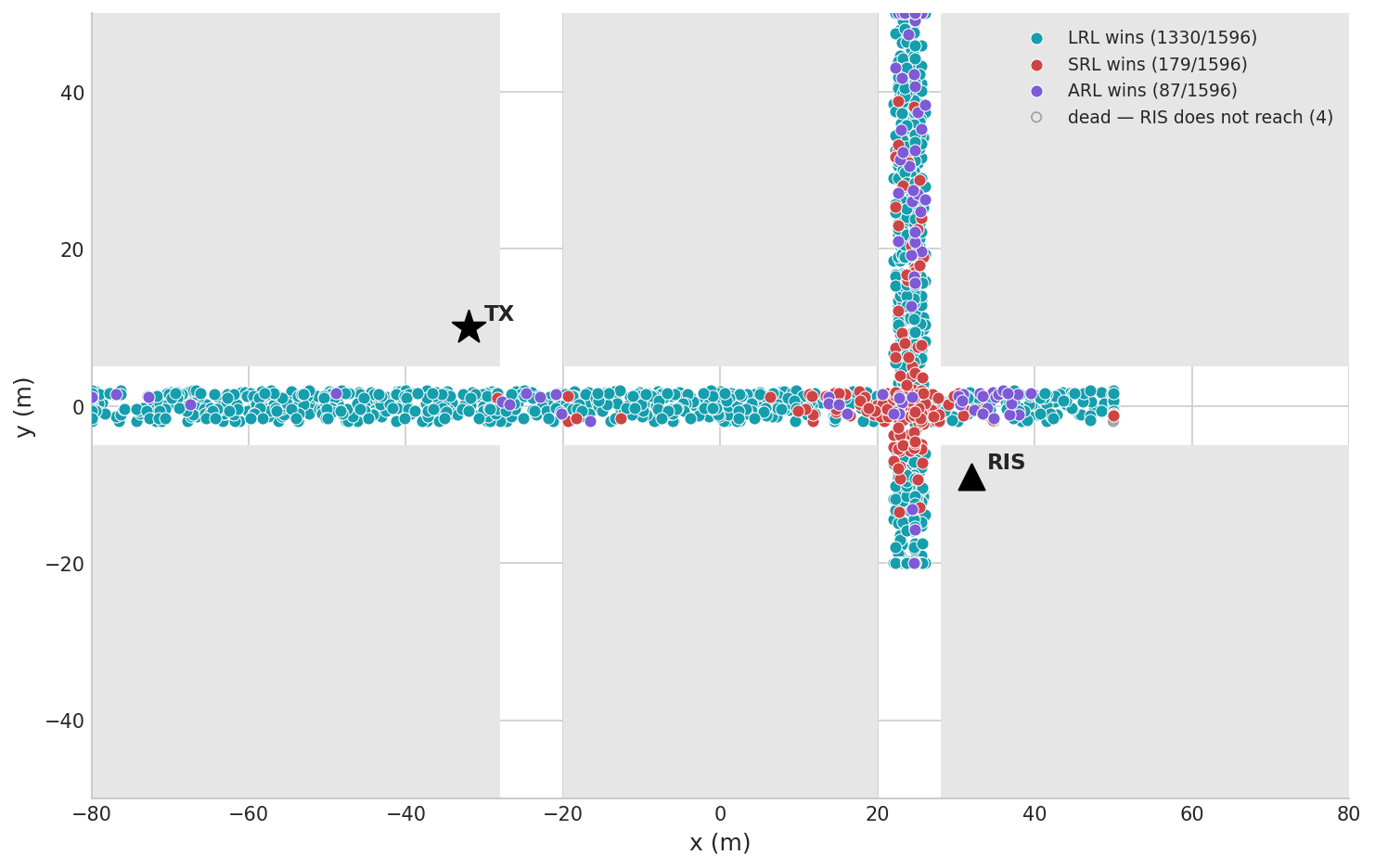}\label{fig:win_map}}\hfill
  \subfloat[Win share by distance to the RIS.]{%
    \includegraphics[width=0.49\textwidth]{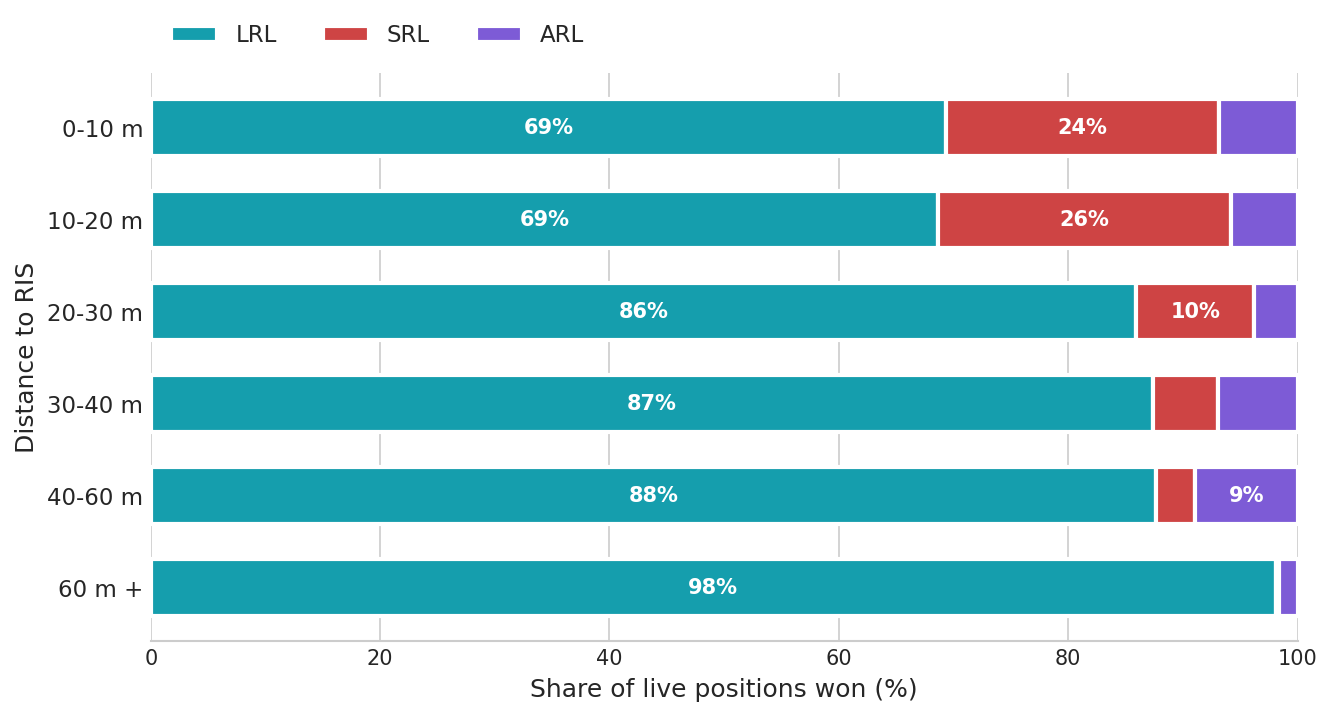}\label{fig:win_by_distance}}
  \caption{Highest-rate policy.}
  \label{fig:winmap}
\end{figure*}

Fig.~\ref{fig:winmap} presents the spatial and distance-dependent comparison of the three trained policies, LRL, SRL and ARL. Fig.~\ref{fig:win_map} shows a win map of the evaluation scenario, while Fig.~\ref{fig:win_by_distance} breaks the win share down by the receiver's distance to the RIS.

In Fig.~\ref{fig:win_map}, each point is one receiver position along the 50 fixed evaluation routes. Each point is coloured by the policy that achieves the highest data rate at that position. The grey rectangles are the blocked zones (buildings), which leave a cross-shaped street layout. One street runs horizontally along $y \approx 0$ from $x = -80$~m to $x = 50$~m, and a second street runs vertically at $x \approx 24$~m from $y = -20$~m to $y = 50$~m. The TX is placed at $(-32, 10)$~m and the RIS at $(32, -9)$~m. The figure shows that the LRL wins at 1330 of the 1596 live positions (83.3\%), while the SRL wins at 179 positions (11.2\%) and the ARL at only 87 positions (5.5\%). Four positions at the eastern end of the horizontal street ($x = 50$~m) are marked as unreachable, because the RIS does not reach them. The LRL dominates the western part of the horizontal street almost completely, far from the RIS. The SRL and ARL wins are instead concentrated around the intersection and along the vertical street, which are the areas closest to the RIS.

This spatial pattern is quantified in Fig.~\ref{fig:win_by_distance}, which shows the win share of each policy in six distance bands, from 0--10~m to beyond 60~m from the RIS. The LRL wins the majority of positions in every band, and its share grows steadily with distance. In the two nearest bands, 0--10~m and 10--20~m, the LRL wins 69\% of positions, while the SRL is most competitive there with 24\% and 26\%. From 20~m onward, the LRL share rises to 86\% at 20--30~m, 87\% at 30--40~m and 88\% at 40--60~m, and reaches 98\% beyond 60~m. At the same time, the SRL share falls to 10\% and then to only a few percent. The ARL stays below 10\% in every band, and its highest share is 9\% at 40--60~m.


Overall, the two sub-figures show that the LRL advantage is not limited to one region of the scenario. The LRL delivers the best RIS phase configuration at most positions across the whole map and in every distance band. The near-RIS region, within about 20~m, is the most challenging part of the scenario, and it is where the SRL remains most competitive. Even there, however, the LRL wins more than two thirds of the positions and provides the largest absolute rate gains.

\begin{figure}[!t] 
  \centering
  \subfloat[LRL]{%
    \includegraphics[width=0.48\textwidth]{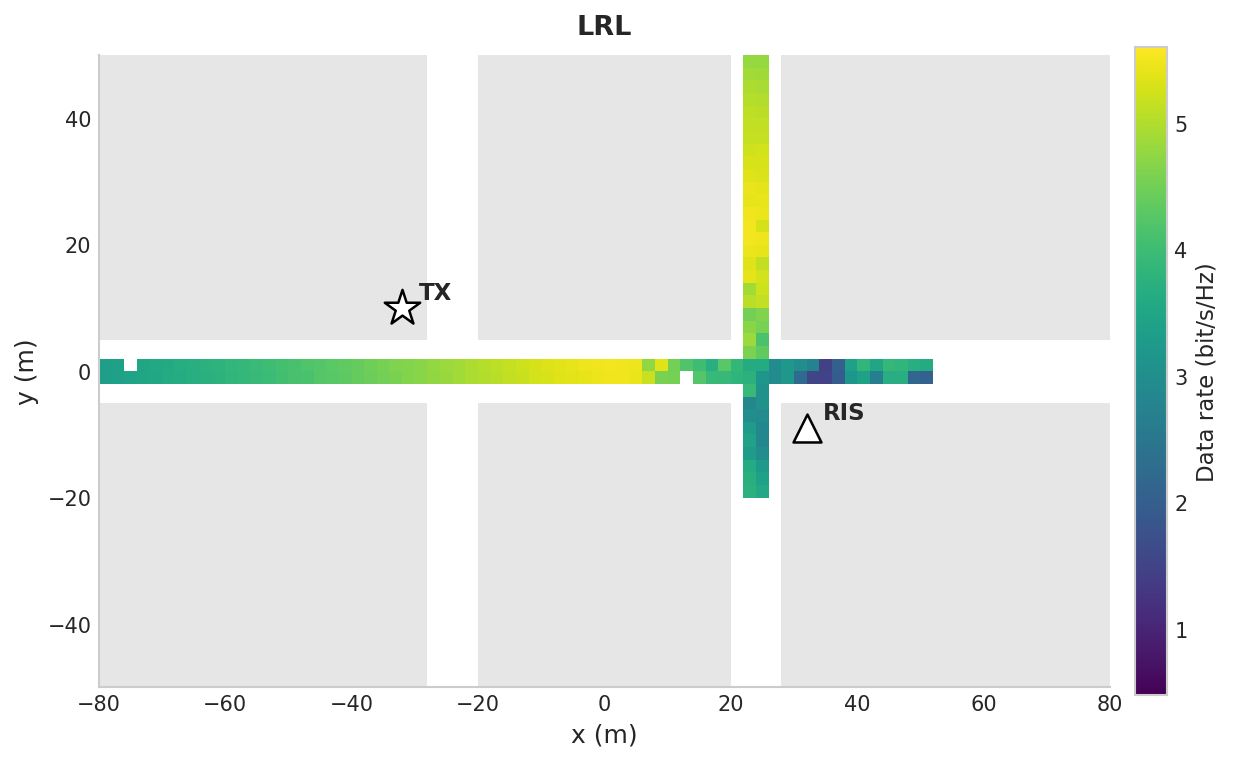}\label{fig:heatmap_lrl}}\hfill
  \subfloat[SRL]{%
    \includegraphics[width=0.48\textwidth]{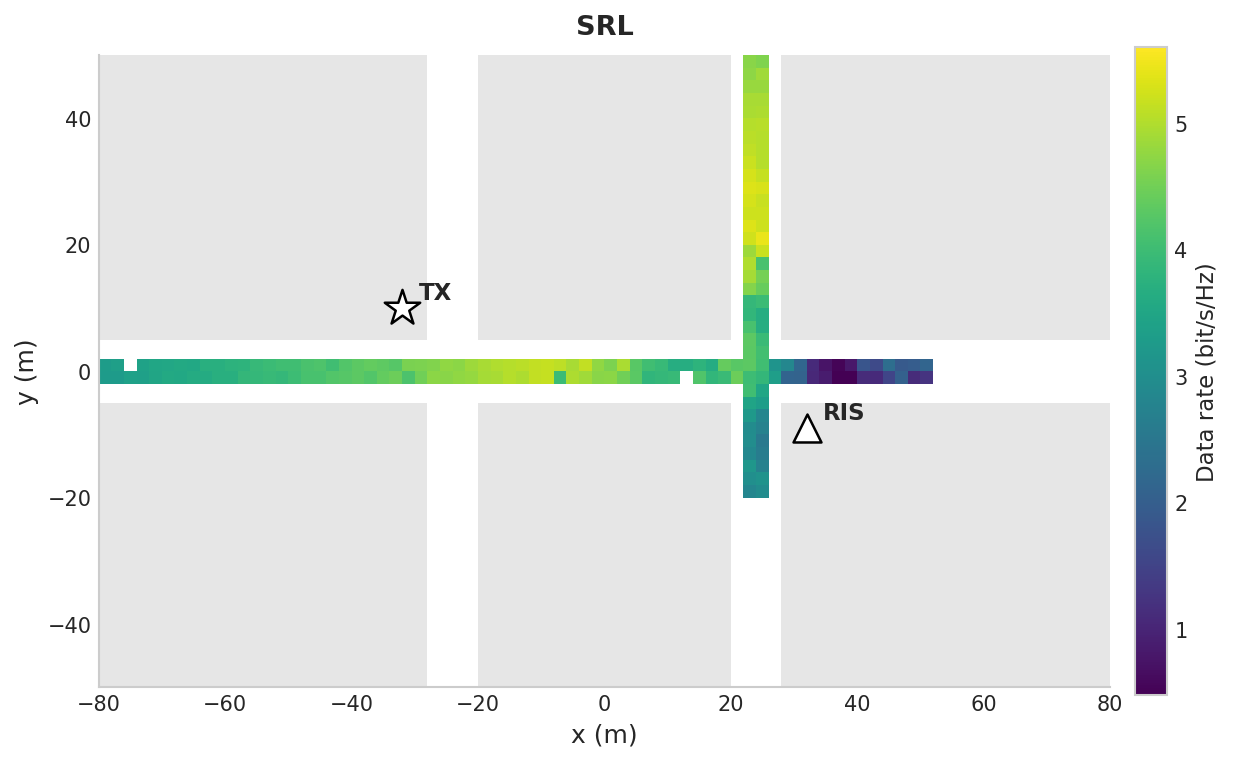}\label{fig:heatmap_srl}}\hfill
  \subfloat[ARL]{%
    \includegraphics[width=0.48\textwidth]{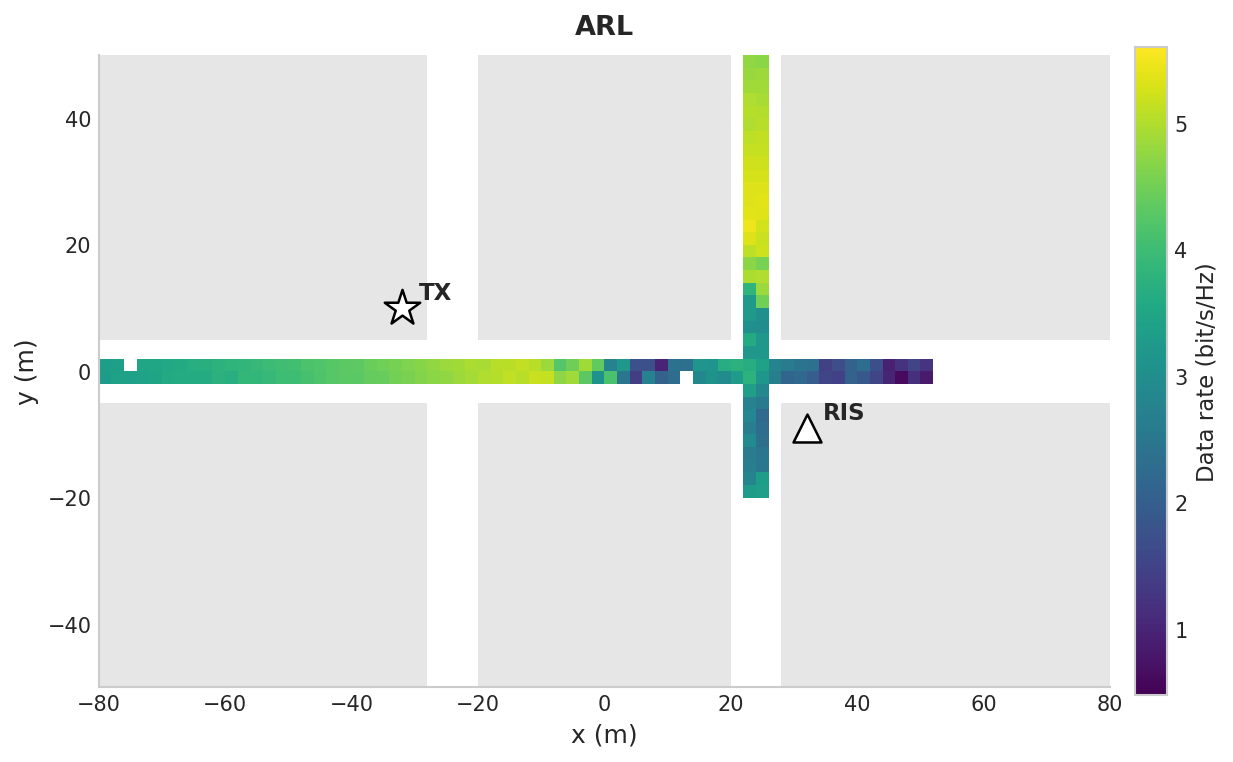}\label{fig:heatmap_arl}}
  \caption{Mean achievable data rate.}
  \label{fig:heatmap}
\end{figure}

Fig.~\ref{fig:heatmap} presents data-rate heatmaps of the evaluation scenario for the three trained policies: LRL in Fig.~\ref{fig:heatmap_lrl}, SRL in Fig.~\ref{fig:heatmap_srl} and ARL in Fig.~\ref{fig:heatmap_arl}. The results come from the receiver positions driven along the 50 fixed evaluation routes. These positions are grouped into 2~m $\times$ 2~m cells, and each cell is coloured by the mean achievable data rate (bit/s/Hz) of the positions inside it. All sub-figures share one colour scale, from about 0.5 to 5.6~bit/s/Hz, so equal colours mean equal data rates across the three policies. The grey rectangles are the blocked zones (buildings). The TX is placed at $(-32, 10)$~m and the RIS at $(32, -9)$~m. Street cells that no route passes through are left blank.

The three heatmaps share the same broad pattern, which is set by the geometry of the scenario. The data rate is highest in the middle of the horizontal street, between $x \approx -20$~m and $x \approx 5$~m, and along the northern part of the vertical street, where all three policies reach around 5~bit/s/Hz. It is lower at the far western end of the horizontal street and along the southern part of the vertical street, where the rate falls to about 3~bit/s/Hz. The differences between the policies appear mainly in the middle and eastern parts of the scenario. In the middle section of the horizontal street ($-20~\mathrm{m} \leq x < 20$~m), the LRL achieves a mean of 5.0~bit/s/Hz, compared with 4.5~bit/s/Hz for the SRL and 3.6~bit/s/Hz for the ARL. The ARL's rate collapses to about 1--2~bit/s/Hz here, over a stretch from $x \approx 0$~m to $x \approx 20$~m. The largest differences appear on the eastern section of the horizontal street ($x \geq 28$~m), right next to the RIS. There, the SRL and ARL drop to dark blue and purple cells, with means of 1.5 and 1.7~bit/s/Hz, while the LRL keeps a mean of 2.9~bit/s/Hz. Only a few LRL cells fall below 2~bit/s/Hz, around $x \approx 35$~m. The LRL also shows the smoothest colour transitions along both streets, while the SRL and ARL maps are more irregular from cell to cell.

\begin{figure*}[!t]
  \centering
  \subfloat[LRL]{%
    \includegraphics[width=0.32\textwidth]{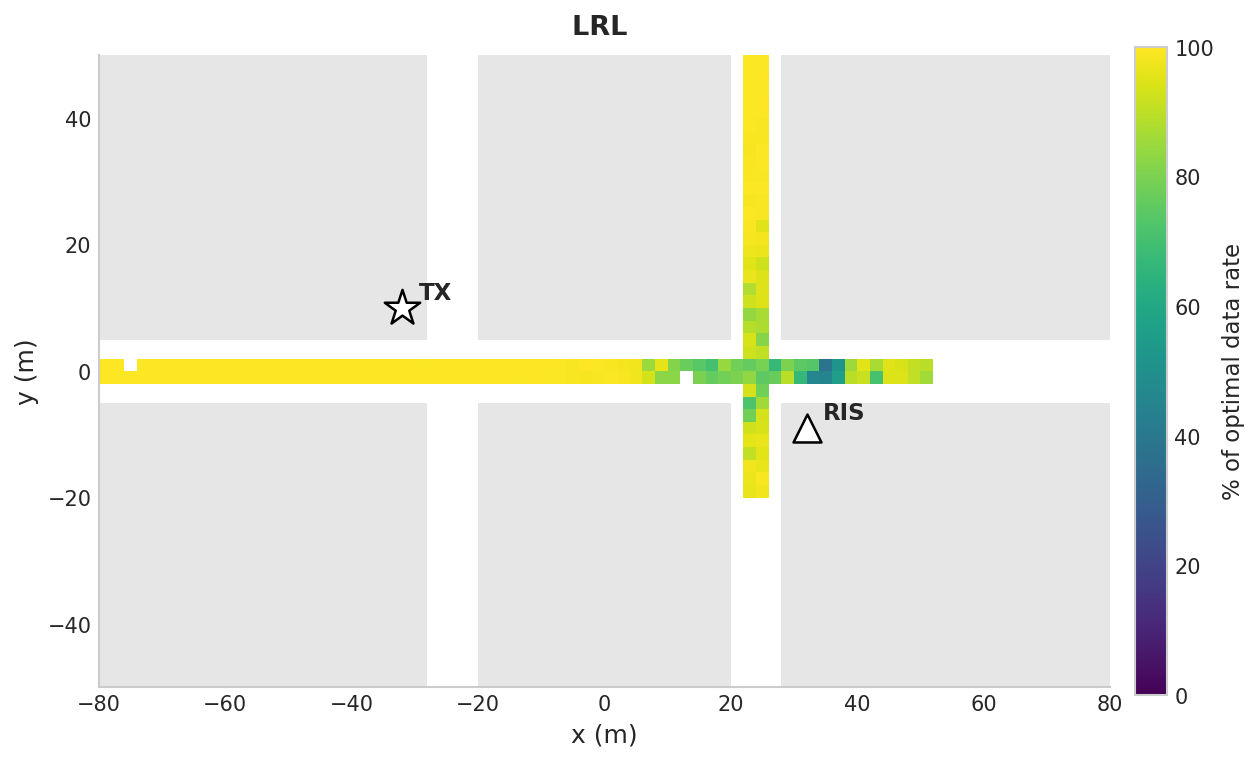}\label{fig:heatmap_pct_lrl}}\hfill
  \subfloat[SRL]{%
    \includegraphics[width=0.32\textwidth]{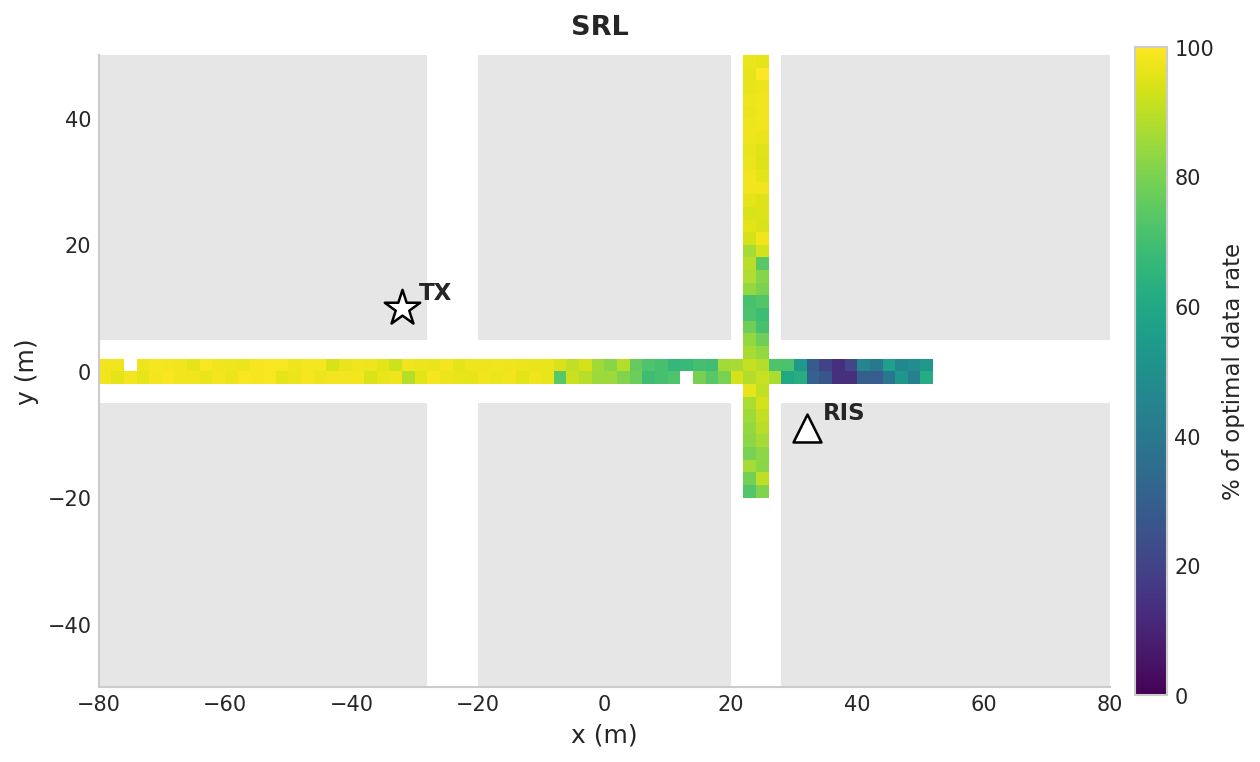}\label{fig:heatmap_pct_srl}}\hfill
  \subfloat[ARL]{%
    \includegraphics[width=0.32\textwidth]{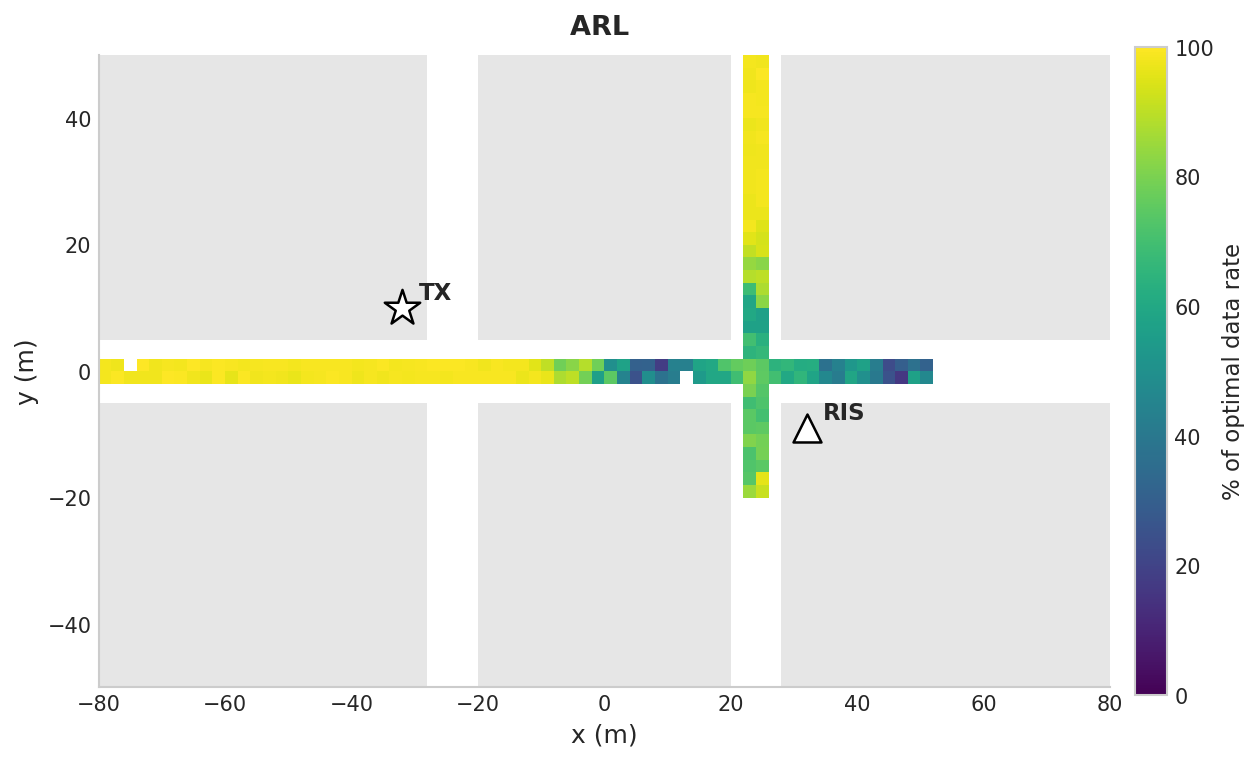}\label{fig:heatmap_pct_arl}}
  \caption{Data rate as a percentage of the optimal data rate.}
  \label{fig:heatmap_pct}
\end{figure*}

Fig.~\ref{fig:heatmap} shows absolute data rates, which depend strongly on where the receiver is. To separate the quality of each policy's phase configuration from this geometric effect, Fig.~\ref{fig:heatmap_pct} shows the same maps normalised to the optimal data rate at each position: LRL in Fig.~\ref{fig:heatmap_pct_lrl}, SRL in Fig.~\ref{fig:heatmap_pct_srl} and ARL in Fig.~\ref{fig:heatmap_pct_arl}. The colour scale is fixed from 0\% to 100\% for all three sub-figures, and yellow cells mean the policy achieves the optimal rate.

The LRL map in Fig.~\ref{fig:heatmap_pct_lrl} is almost entirely yellow. On average, the LRL reaches 93.2\% of the optimal rate, and it stays within 90\% of the optimum at 83.0\% of positions. In the western section of the horizontal street, it reaches 99.8\% of the optimum, and along the vertical street it reaches 96.4\% in the north and 93.4\% in the south. Its only clearly weaker areas are the intersection and the eastern street section, next to the RIS, where it reaches about 78--79\% of the optimum.

The SRL in Fig.~\ref{fig:heatmap_pct_srl} and the ARL in Fig.~\ref{fig:heatmap_pct_arl} also come close to the optimum in the western section (97.4\% and 98.5\%) and along the northern part of the vertical street (90.5\% and 89.1\%). Both fall off much more sharply towards the RIS, however. In the middle section of the horizontal street, the SRL reaches 84.0\% of the optimum and the ARL only 67.9\%. The ARL cells between $x \approx 0$~m and $x \approx 20$~m drop to about 20--40\%. On the eastern street section, the SRL falls to 39.9\% and the ARL to 47.0\% of the optimum, compared with 78.6\% for the LRL. The share of positions below 50\% of the optimum is 3.2\% for the LRL, 7.8\% for the SRL and 12.3\% for the ARL. The only region where another policy beats the LRL is the intersection itself. There, the SRL reaches 88.6\% of the optimum against 78.5\% for the LRL. This matches the SRL wins concentrated around the intersection in the win map of Fig.~\ref{fig:win_map}.

In conclusion, Figs.~\ref{fig:heatmap} and~\ref{fig:heatmap_pct} show that the receiver position is determines the absolute data rate, while the adopted policy decides how much of the available rate is actually achieved. Far from the RIS, all three policies perform close to the optimum, so the RIS phase configuration is not the limiting factor. The policies separate in the region near the RIS, where small changes in receiver position require large changes in the phase configuration. In that region, the LRL keeps a high share of the optimal rate, while the SRL and especially the ARL lose a large part of it. This confirms that the LRL tracks the receiver more accurately exactly where beam tracking is hardest.

\begin{figure}[!t]
  \centering
  \includegraphics[width=\columnwidth]{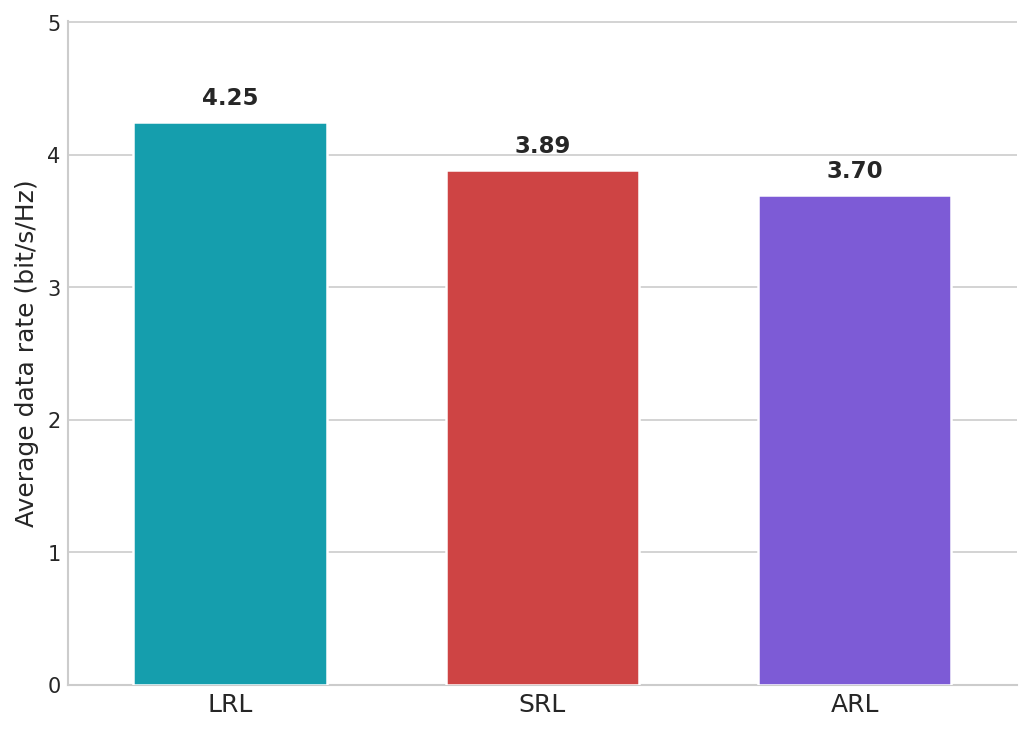}
  \caption{Average achievable data rate.}
  \label{fig:bar_datarate}
\end{figure}

Fig.~\ref{fig:bar_datarate} presents a bar chart comparing the average achievable data rate (bit/s/Hz) of the three trained policies. The y-axis spans from 0 to 5~bit/s/Hz. The LRL reaches the highest mean data rate, 4.25~bit/s/Hz. The SRL follows with 3.89~bit/s/Hz, and the ARL achieves 3.70~bit/s/Hz. In relative terms, the LRL beats the SRL by about 9.2\% and the ARL by about 14.8\%, while the SRL is about 5.1\% ahead of the ARL. Compared with the optimal phase configuration, which averages 4.54~bit/s/Hz, the LRL reaches 93.2\% of the optimal rate on average, against 84.9\% for the SRL and 81.4\% for the ARL. The LRL also shows the lowest spread across positions, with a standard deviation of 1.04~bit/s/Hz, compared with 1.19 for the SRL and 1.29 for the ARL. These results confirm that the liquid neural network architecture gives the RIS phase policy a clear spectral efficiency advantage. It also delivers more consistent performance across receiver positions than the spiking and ARL alternatives.

\begin{figure}[!t]
  \centering
  \includegraphics[width=\columnwidth]{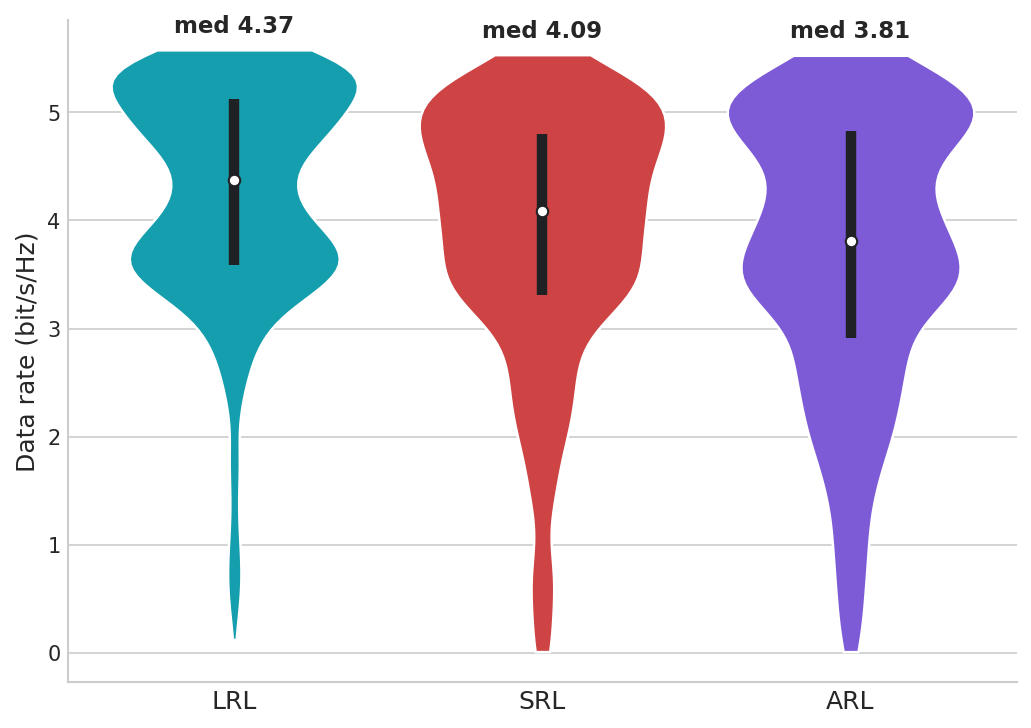}
  \caption{Distribution of the achievable data rate.}
  \label{fig:violin_datarate}
\end{figure}

Fig.~\ref{fig:violin_datarate} presents a violin plot of the achievable data rate (bit/s/Hz) for the three trained policies: LRL, SRL and ARL. As in Fig.~\ref{fig:bar_datarate}, the results are evaluated over the 1596 live receiver positions of the 50 fixed evaluation routes. Each violin shows how the data rate is distributed across positions. The black bar inside each violin marks the interquartile range, the white dot marks the median, and the median value is printed above each violin. The y-axis spans from 0 to about 5.6~bit/s/Hz. The LRL achieves the highest median data rate, 4.37~bit/s/Hz, followed by the SRL with 4.09~bit/s/Hz and the ARL with 3.81~bit/s/Hz. All three policies reach a similar peak rate of about 5.5~bit/s/Hz, so the difference between them lies in the lower part of the distribution. The LRL distribution is concentrated in the upper region, with an interquartile range of 3.59--5.13~bit/s/Hz and only a thin tail below 3~bit/s/Hz. The SRL has a wider lower tail, and the ARL has the widest spread of the three, with an interquartile range of 2.91--4.83~bit/s/Hz and a broad tail that reaches down to almost 0~bit/s/Hz. This is also reflected in the share of low-rate positions. The data rate drops below 2~bit/s/Hz at only 3.7\% of positions for the LRL, compared with 7.9\% for the SRL and 11.4\% for the ARL. Similarly, the 10th-percentile rate is 3.11~bit/s/Hz for the LRL, compared with 2.24~bit/s/Hz for the SRL and 1.89~bit/s/Hz for the ARL. These results show that the LRL raises the average data rate and also makes it more reliable, with fewer positions where the RIS phase configuration performs poorly.

\begin{figure}[!t]
  \centering
  \subfloat[Share of positions reaching at least a fraction of the optimal rate.]{%
    \includegraphics[width=\columnwidth]{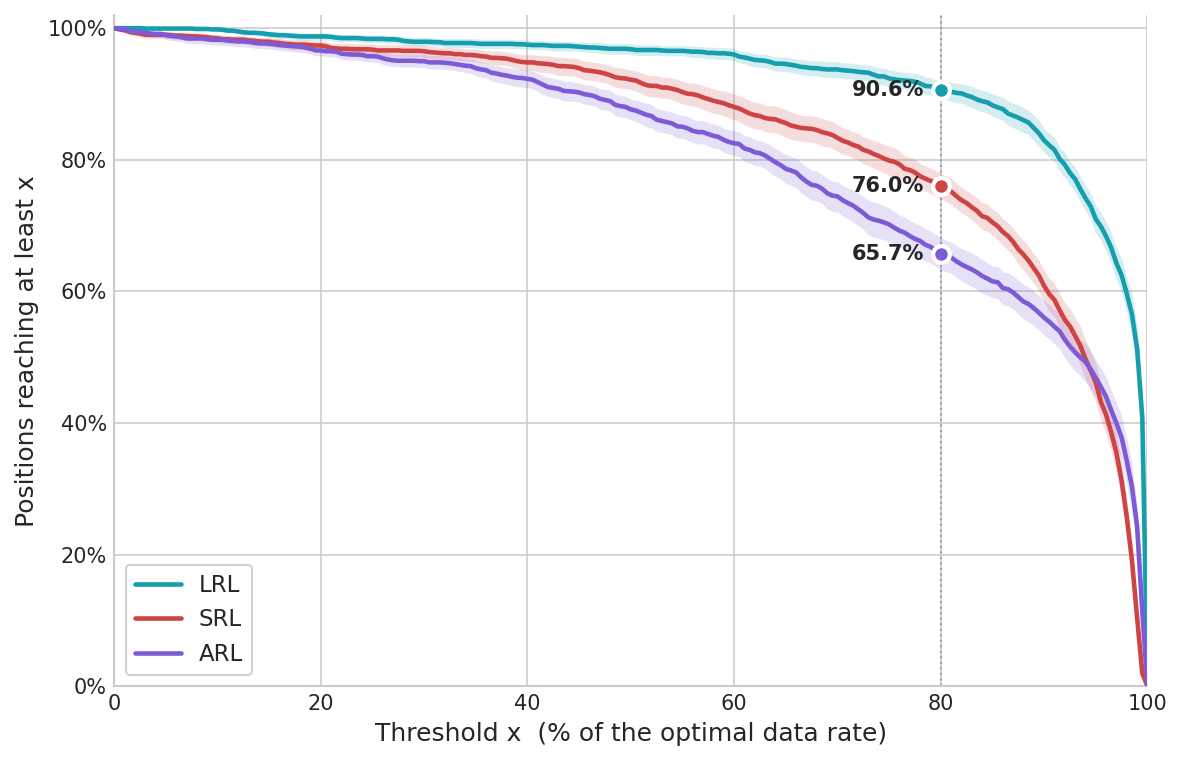}\label{fig:outage_pct}}\\
  \subfloat[Share of positions reaching at least an absolute data rate.]{%
    \includegraphics[width=\columnwidth]{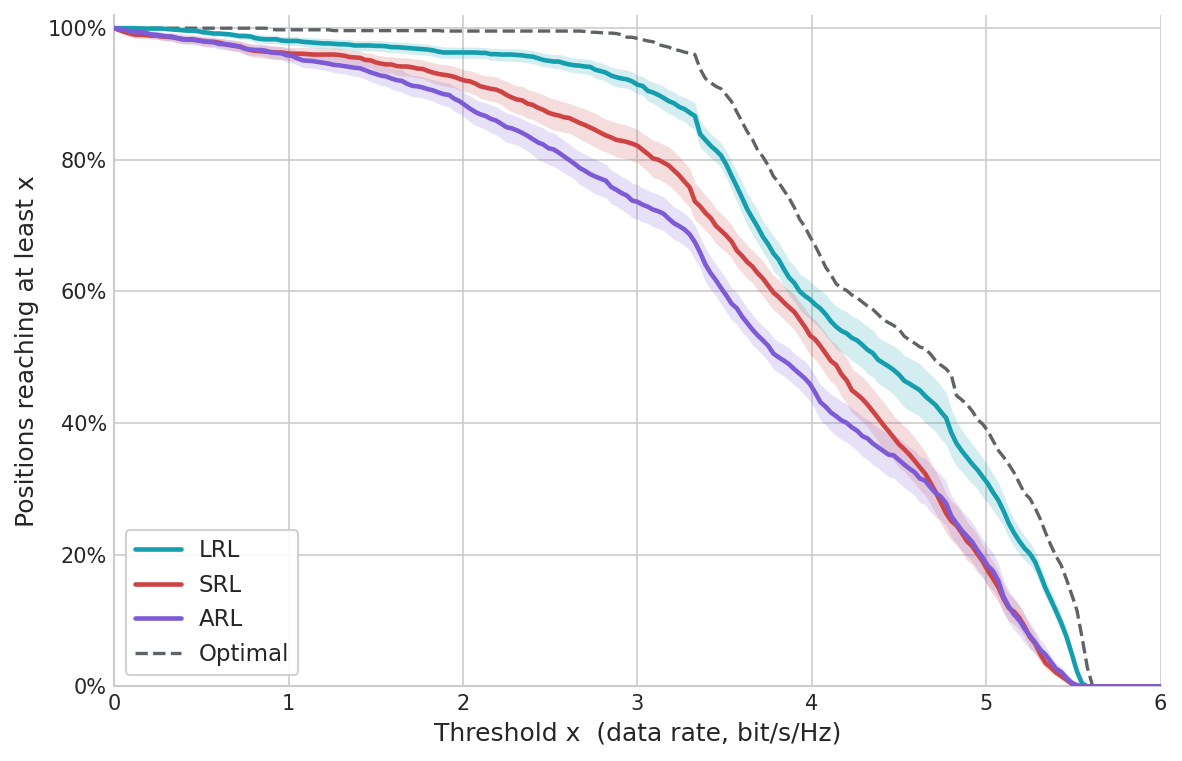}\label{fig:outage_rate}}
  \caption{Reliability of the policies.}
  \label{fig:outage}
\end{figure}

Fig.~\ref{fig:outage_pct} shows, for each policy, the percentage of tested receiver positions at which the policy reaches at least a given fraction of the optimal data rate. The horizontal axis is the threshold $\xi$, expressed as a percentage of the optimal data rate at the same position. The vertical axis is the percentage of the 1596 tested positions. A higher curve therefore means a more reliable policy. Every curve starts at 100\% for $\xi = 0$ and falls towards 0\% as $\xi$ approaches the optimum. The LRL curve lies above the SRL and ARL curves over almost the entire range. It stays nearly flat up to $\xi \approx 60\%$ and drops sharply only in the last few percent before the optimum. The SRL and ARL curves start to decline much earlier and fall steadily over the whole range. At the marked threshold of 80\%, LRL reaches at least 80\% of the optimal data rate at 90.6\% of the positions, while SRL does so at 76.0\% and ARL at only 65.7\%. Equivalently, the policy falls below 80\% of the optimum at 9.4\% of positions for LRL, 24.0\% for SRL and 34.3\% for ARL, so SRL and ARL miss this level about 2.6 and 3.6 times as often as LRL. The gap grows at stricter thresholds. LRL reaches 90\% of the optimum at 83.0\% of positions, against 60.8\% for SRL and 56.0\% for ARL. It comes within 0.5\% of the optimum at 40.9\% of positions, against 2.0\% and 11.3\%. The gap also holds at the low end; in its worst 1\% of positions, LRL still delivers at least 15.8\% of the optimal rate, whereas SRL and ARL drop to about 5\%. Consequently, it becomes clear that LRL is the most robust of the three policies. It delivers near-optimal beams at most positions, and when it does fall short, the loss is both less frequent and less severe. SRL and ARL show a heavier tail of poorly configured positions, with ARL the least reliable. This difference would not show in a median alone: the median is 99.1\% of the optimum for LRL, and 94.0\% and 93.5\% for SRL and ARL.

While Fig.~\ref{fig:outage_pct} measures how close each policy comes to the best possible configuration, Fig.~\ref{fig:outage_rate} shows what this means for the data rate that the receiver actually gets. Its horizontal axis is an absolute data-rate threshold $\xi$ in bit/s/Hz, which corresponds to the outage definition commonly used in link budgets. The vertical axis is again the percentage of tested positions at which the policy reaches at least $\xi$. The dashed curve shows the optimal configuration. It is an upper bound that no policy can exceed, so the vertical gap between a policy's curve and the dashed curve is the performance still left to gain. All four curves follow the same path: a plateau near 100\% at low rates, a steep decline between roughly 3 and 5~bit/s/Hz, and a drop to zero just above 5.5~bit/s/Hz. This shape comes from the optimal curve and reflects the geometry of the scene: at most positions, even the optimal configuration supports only 3.5--5~bit/s/Hz. Within this common path, LRL stays closest to the optimal curve along its whole length. At a requirement of 2~bit/s/Hz, LRL serves 96.3\% of positions, compared with 92.1\% for SRL and 88.6\% for ARL, while the optimum serves 99.6\%. At 3~bit/s/Hz the gap widens to 91.4\%, 82.1\% and 73.6\%, against 98.4\% for the optimum. The SRL and ARL curves start to decline well before the optimal curve does. Their losses therefore also occur at positions that could support a high rate, not only at positions with an inherently weak channel. At high thresholds the SRL and ARL curves come together below LRL: at 5~bit/s/Hz, LRL still serves 30.9\% of positions, against 18.0\% and 18.7\%. This figure indicates the ranking seen in Fig.~\ref{fig:outage_pct} in terms of actual link quality. The higher robustness of LRL relative to the optimum becomes the highest coverage at every practical rate requirement and the smallest gap to the optimal configuration. The mean data rate is 4.25~bit/s/Hz for LRL, against 4.54~bit/s/Hz for the optimum and 3.89 and 3.70~bit/s/Hz for SRL and ARL. Overall, LRL provides the most reliable RIS beam configuration, SRL comes second, and ARL has the heaviest tail of poor beams.

\begin{figure}[!t]
  \centering
  \subfloat[Scenario 1]{%
    \includegraphics[width=\columnwidth]{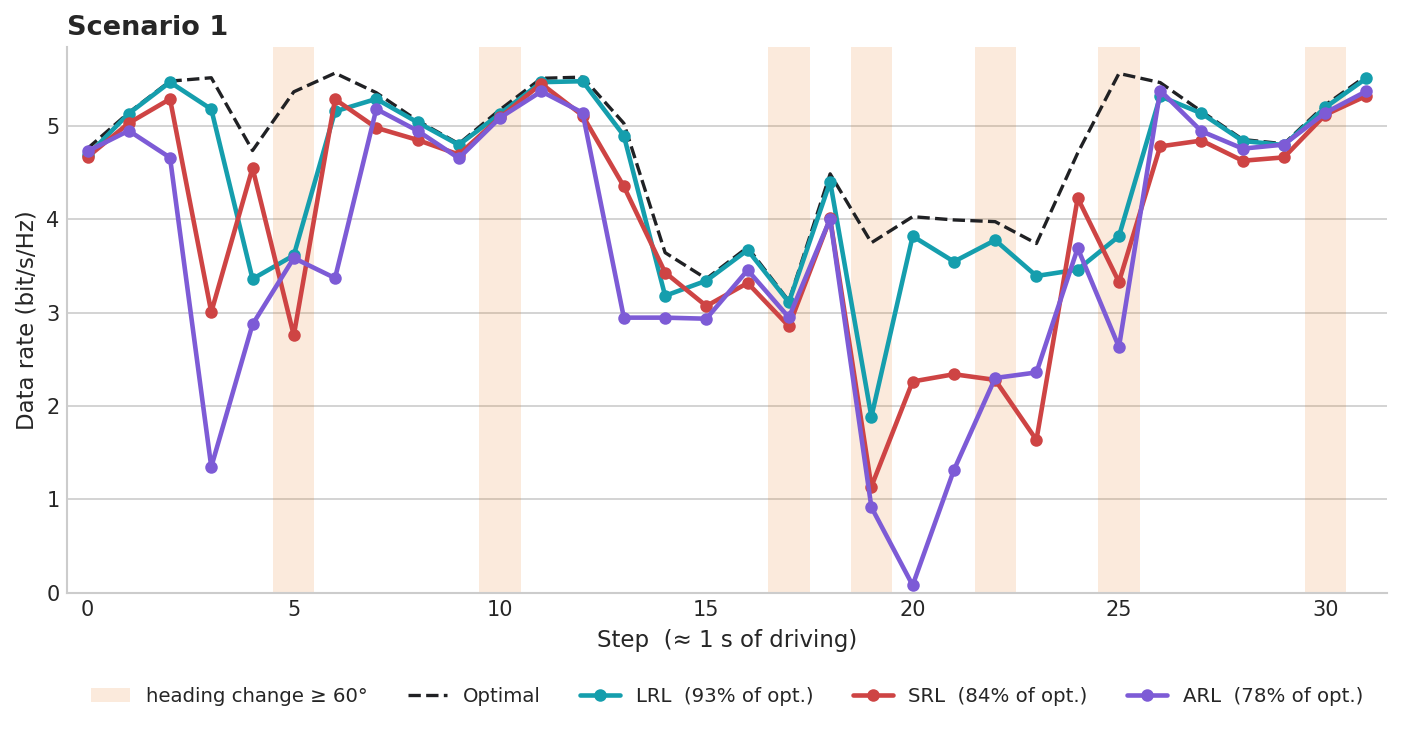}\label{fig:route_10}}\\
  \subfloat[Scenario 2]{%
    \includegraphics[width=\columnwidth]{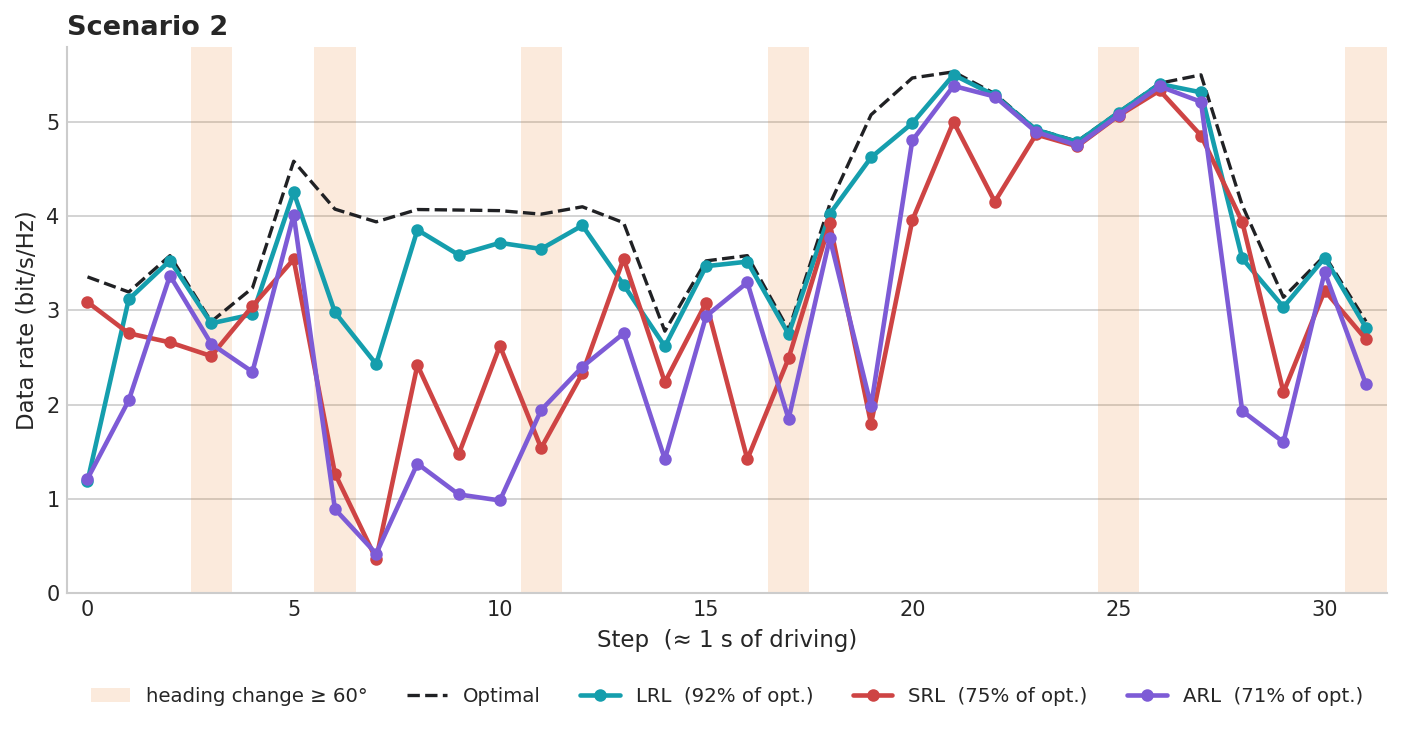}\label{fig:route_33}}\\
  \subfloat[Scenario 3]{%
    \includegraphics[width=\columnwidth]{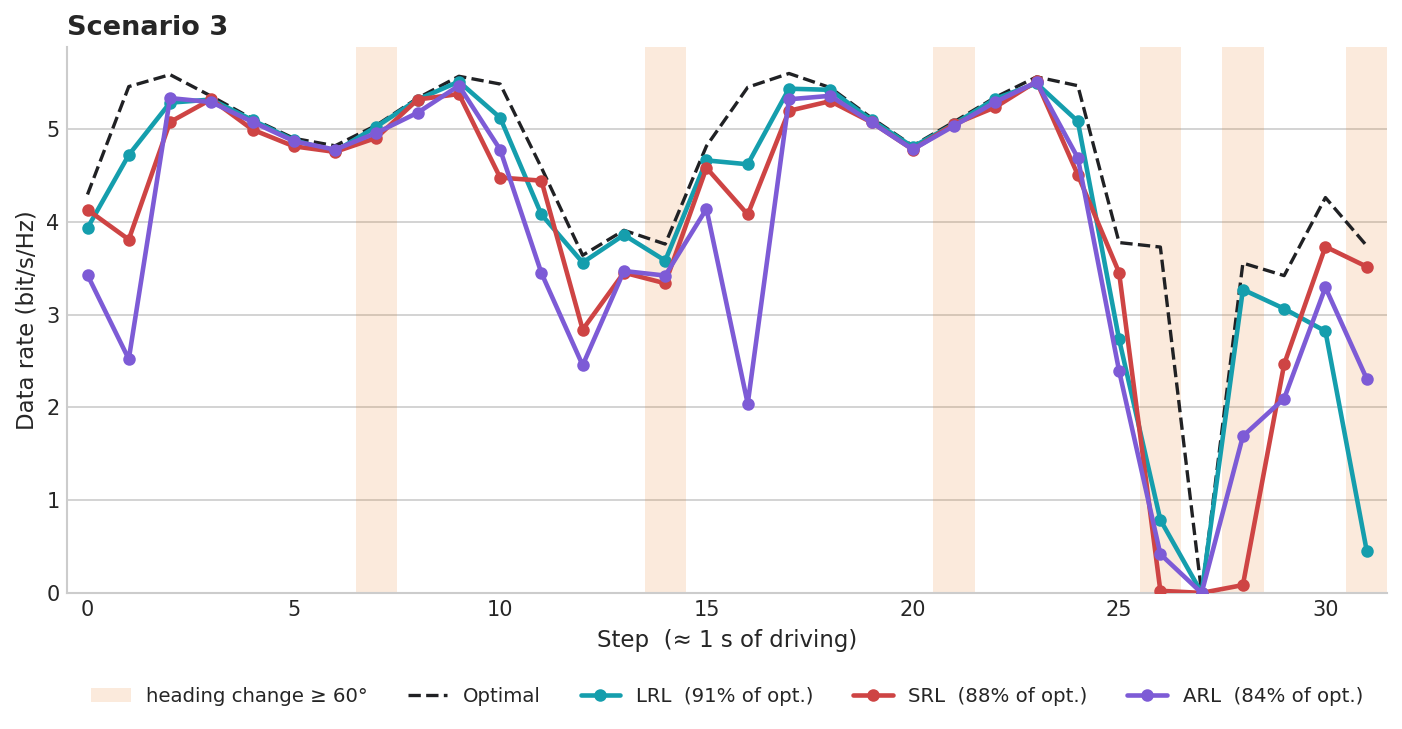}\label{fig:route_35}}
  \caption{Beam-tracking performance during vehicle manoeuvres.}
  \label{fig:route_trace}
\end{figure}

Fig.~\ref{fig:route_trace} shows how the three trained policies track the receiver step by step in three different scenarios, shown in Figs.~\ref{fig:route_10}, \ref{fig:route_33} and \ref{fig:route_35}. Each step corresponds to about 1~s of driving, and at every step the policy must set the RIS phases for the position the vehicle will reach next. The curves show the data rate (bit/s/Hz) achieved by each policy, and the dashed black line shows the optimal rate as an upper bound. Shaded bands mark steps where the heading changes by at least $60^\circ$, covering both turns at the intersection and U-turns at the street ends. The scenarios were selected because they contain the most manoeuvres among the 50 evaluation routes, independently of policy performance, and are therefore the most demanding tracking cases. Across Scenarios 1, 2 and 3, the LRL achieves 93\%, 92\% and 91\% of the optimal rate, the SRL 84\%, 75\% and 88\%, and the ARL 78\%, 71\% and 84\%.

The three scenarios show a consistent pattern. On the northern part of the vertical street, far from the RIS, all policies stay close to the optimum and   their curves nearly overlap. Differences appear when the vehicle turns onto the eastern street section or passes the intersection near the RIS. There,   the SRL and ARL repeatedly drop well below the optimum, sometimes to almost zero, often for several consecutive steps. This is most visible in Scenario   2 (Fig.~\ref{fig:route_33}): after the turn onto the eastern section, the SRL and ARL lose most of the available rate for several steps, while the LRL   recovers immediately and keeps following the optimum. The LRL's own drops are mostly single-step dips. Scenario 3 (Fig.~\ref{fig:route_35}) is the least   favourable case for the LRL: at the end of the route the vehicle enters the dead end of the eastern section, where the optimal rate itself briefly   falls to zero and all policies lose the link. Even there, the LRL recovers faster and achieves the highest share of the optimal rate over the whole   scenario.
  
Overall, the scenarios reveal the beam-tracking behaviour behind the pooled results. All policies perform well when the vehicle moves steadily far from   the RIS. The LRL's advantage arises during manoeuvres and near-RIS sections, where the required phase configuration changes rapidly: it stays closer to   the optimum and recovers within one step, whereas the SRL and ARL tend to lose several consecutive steps. This supports the use of liquid neural   networks for RIS beam tracking in dynamic mobility scenarios.
  
\color{black}

\section{Conclusions}\label{S:Conclusions}
Beam tracking in RIS-empowered wireless systems requires the phase profile to be computed from past measurements and applied to a channel the   mobile user has not yet reached, a requirement that static position-to-phase mappings cannot fulfill. This paper addressed that gap by formulating RIS   control as one-step-ahead predictive tracking, in which the agent observes only a window of $K$ past positions of a vehicular UE and is scored at the   position reached one control interval later, and by fairly comparing LNN, SNN and ANN actors within an identical PPO-based training pipeline evaluated   through ray tracing of an urban street canyon. The results showed that the continuous-time dynamics of the LRL framework consistently outperform both   the discrete spiking behavior of SRL and the feed-forward ARL baseline, winning at $83.3$\% of the tested positions and reaching $93.2$\% of the optimal   data rate on average, against $84.9$\% and $81.4$\%, respectively. A particularly notable result is that LRL achieved roughly $9$\% and $15$\% higher   average data rate than SRL and ARL, while reaching at least $80$\% of the optimum at $90.6$\% of positions and recovering within a single step after   manoeuvres and near-RIS transitions, where SRL and ARL lose the link for several consecutive steps, underscoring the practical advantage of liquid   architectures for accurate and robust RIS beam tracking.

\bibliographystyle{IEEEtran}
\bibliography{IEEEabrv,refs}

\end{document}